\documentclass[final,5p,times,twocolumn,authoryear]{elsarticle}
\usepackage[utf8]{inputenc}
\usepackage{amssymb}
\usepackage{lineno}

\usepackage{xcolor}

\usepackage{graphicx}	
\usepackage{amsmath}	
\usepackage{hyperref}
\usepackage{multirow}
\usepackage{wasysym}
\usepackage{soul}
\usepackage{newtxtext,newtxmath}

\newcommand{\fetwentysix}{\mbox{\textnormal{Fe~{\sc XVI}}\/}}

\newcommand{\alpro}{\textsc{ALPro}} 
\newcommand{\arepo}{\textsc{Arepo}}
\newcommand{\pandas}{\texttt{pandas}}
\newcommand{\matplotlib}{\texttt{matplotlib}}
\newcommand{\numpy}{\texttt{numpy}}

\newcommand{\xrism}{XRISM\/}

\newcommand{\numberofrays}{216} 

\newcommand{\axaf}{Chandra} 
\newcommand{\hitomi}{Hitomi}

\newcommand{\xspec}{\textsc{Xspec}} 
\newcommand{\pyxspec}{\textsc{PyXspec}} 
\newcommand{\python}{\textsc{Python}}

\newcommand{\ma}{$m_\mathrm{a}$}
\newcommand{\omegapl}{$\omega_\mathrm{pl}$}
\newcommand{\beamenergy}{$E$}
\newcommand{\gag}{$g_\mathrm{a\gamma}$}
\newcommand{\ngc}{NGC~1275\/} 
\newcommand{\sourceshortname}{H~1821+643\/}

\newcommand{\athena}{Athena}
\newcommand{\newathena}{NewAthena}
\newcommand{\nustar}{NuSTAR}

\newcommand{\fermi}{Fermi}

\begin{document}

\begin{frontmatter}

\title{Probing very-light axion-like particles using the X-ray transparency of galaxy clusters with NewAthena/X-IFU.\tnoteref{label00}}

\author[cfa,umbc]{{J\'ulia M.~Sisk-Reyn\'es}\tnoteref{tn1}}
\author[cfa,southampton,manny]{Henry Hiscocks}
\author[unam,cfa]{Paola Dom\'inguez-Fern\'andez}
\author[cfa]{John ZuHone}
\author[stockholm]{Thong T.Q.~Nguyen}
\author[cfa]{\mbox{Ralf M.~Konietzka}}
\author[umd,jsi]{Christopher S.~Reynolds}
\author[ou]{Toby Wallage}
\author[udp,eureka,yale]{Alessandro Peca}
\author[bonn,dynaverse]{Florian Pacaud}

\affiliation[cfa]{organization={Center for Astrophysics $|$ Harvard \& Smithsonian},
            addressline={60 Garden Street}, 
            city={Cambridge},
            postcode={MA 02138}, 
            country={USA}}
\affiliation[umbc]{organization={Department of Physics, University of Maryland Baltimore County},
            addressline={1000 Hilltop Cir}, 
            city={Baltimore},
            postcode={MD 21201}, 
            country={USA}}
\affiliation[southampton]{organization={School of Physics and Astronomy, University of Southampton},
            city={Southampton},
            postcode={SO17 1BJ}, 
            country={United Kingdom}}
\affiliation[manny]{organization={Jodrell Bank Centre for Astrophysics, Department of Physics and Astronomy, The University of Manchester},
            addressline={Alan Turing Building, Oxford Road}, 
            city={Manchester},
            postcode={M13 9PL}, 
            country={United Kingdom}}
\affiliation[unam]{organization={Instituto de Ciencias Nucleares,~Universidad Nacional Aut\'onoma de M\'exico},
            addressline={Cto.~Exterior S/N, C.U., Coyoacán}, 
            city={Ciudad de M\'exico},
            postcode={70-543 04510}, 
            country={M\'exico}}

\affiliation[stockholm]{organization={Oskar Klein Center, Stockholm University},
            addressline={Alba Nova}, 
            city={Stockholm},
            postcode={10691}, 
            country={Sweden}}

\affiliation[umd]{organization={Department of Astronomy, University of Maryland},
            addressline={4296 Stadium Dr}, 
            city={College Park},
            postcode={MD 20742}, 
            country={USA}}

\affiliation[jsi]{organization={Joint Space-Science Institute},
            addressline={4296 Stadium Dr}, 
            city={College Park},
            postcode={MD 20742}, 
            country={USA}}

\affiliation[ou]{organization={Centre for Electronic Imaging,~School of Physical Sciences,~The Open University},
            addressline={Walton Hall}, 
            city={Milton Keynes},
            postcode={MK7 6AA}, 
            country={United Kingdom}}

\affiliation[udp]{organization={Universidad Diego Portales, Facultad de Ingenier\'ia y Ciencias, Instituto de Estudios Astrof\'isicos},
addressline={Av.~Ej\'ercito Libertador 441},
city={Santiago},
postcode={8370191},
country={Chile}}

\affiliation[eureka]{organization={Eureka Scientific},
 addressline={2452 Delmer Street, Suite 100},
 city={Oakland, CA},
postcode={94602-3017},
country={USA}}

\affiliation[yale]{organization={Department of Physics, Yale University},
addressline={P.O.~Box 208120},
city={New Haven, CT},
postcode={06520},
country={USA}}  

\affiliation[bonn]{organization={
            Argelander-Institut für Astronomie (AIfA), Universität Bonn},
            addressline={Auf dem Hügel 71}, 
            city={Bonn},
            postcode={53121}, 
            country={Germany}}
\affiliation[dynaverse]{
            organization={Cluster of Excellence ``Our Dynamic Universe'' (DYNAVERSE)},
            addressline={Auf dem Hügel 71}, 
            city={Bonn},
            postcode={53121}, 
            country={Germany}}

\tnotetext[label00]{To be published in the NewAthena Special Issue in the Journal of High Energy Astrophysics (JHEAP)}
\tnotetext[tn1]{Corresponding author: jsiskre1@umbc.edu}

\begin{abstract}
Axion-like particles (ALPs) are hypothetical pseudoscalar particles with potentially important implications for fundamental physics and dark matter (DM). Photon–ALP interactions can induce spectral modulations as X-rays propagate through the magnetized intracluster medium (ICM). The absence of such distortions in deep \axaf/Grating observations of bright cluster-hosted active galactic nuclei (AGN) has set the current tightest constraints on the photon–ALP coupling $g_\mathrm{a\gamma}$ for very-light ALPs (masses $m_\mathrm{a}<{10}^{-12} \ \mathrm{eV}$). With its improved collecting area and spectral resolution, \newathena\ is positioned to extend searches for ALPs beyond current capabilities.~We investigate the sensitivity of \newathena/X-IFU to photon–ALP interactions using a simulated $200 \ \mathrm{ks}$ observation of \ngc, the central AGN of the Perseus cluster.~We consider four prescriptions for the ICM magnetic field: two literature cell-based models and two novel prescriptions based on a magnetohydrodynamic (MHD) simulation of an idealized cluster merger (at both pre-merger and post-merger stages).~From nondetections of ALP-induced spectral distortions, we find that all photon–ALP strengths~$g_\mathrm{a\gamma} > (2.0 - 2.5)\times10^{-13} \ {\mathrm{GeV}}^{-1}$ for the cell-based models and $g_\mathrm{a\gamma} > 4.0\times 10^{-13} \ {\mathrm{GeV}}^{-1}$ for the MHD models will be excluded for masses~$m_\mathrm{a} \leq 10^{-12} \ \mathrm{eV}$~at the 99.7\% level,~exceeding the current best bounds from \axaf/Grating observations.~The MHD models suggest that ALPs are sensitive to non-Gaussianities in the ICM magnetic field.~We also motivate future searches for very-light ALPs with several cluster-hosted AGN,~with possible implications for ALP DM.

\end{abstract}

\begin{keyword}
NewAthena \sep Astroparticle physics \sep Galaxy clusters \sep Magnetic fields \sep Magnetohydrodynamics \sep Dark matter 

\end{keyword}

\end{frontmatter}

\section{Introduction}
\label{sec:sec1}

\noindent Axion-like particles (ALPs) are model-independent generalizations of the Quantum Chromodynamics (QCD) axion \citep{weinberg_1978,wilczek_1978} whose existence is predicted by several leading theories extending beyond the Standard Model of particle physics.~Depending on their mass (\ma) and their coupling to Standard Model particles, ALPs may also account for some or all of the observed dark matter (DM) abundance \citep{abbott+sikivie_1983,dine+fischler_1983,preskill_1983,chadha-day_review_2022}.~Although the theoretical parameter space of ALPs is considerably broader than that of the QCD axion, they share many phenomenological properties.~In particular, ALPs may interact with electromagnetism, enabling the conversion of ALPs into photons -- and vice versa -- as they travel through an external magnetic field \citep{raffelt_1988_mixing}.~The photon--ALP interaction is described by the Lagrangian term\footnote{Equation 2 of \citet{matthews_2022}~shows the full Lagrangian due to ALPs of mass $m_\mathrm{a}$.}
\begin{equation}
\centering 
\label{equation:lagrangian_01}
\mathcal{L}_\mathrm{a\gamma}
= -\frac{1}{4}~g_\mathrm{a\gamma}~a~F_{\mu\nu}\tilde{F}^{\mu\nu}
= g_\mathrm{a\gamma}~a~\mathbf{E}\cdot\mathbf{B},
\end{equation}

\noindent where \gag\ is the photon–ALP coupling strength, $a$ is the ALP field, $\mathbf{E}$~is the electric field, and $\mathbf{B}$~is the external magnetic field.~Therefore,~photon–ALP conversion may occur when the external magnetic field (with a total strength $B$) has non-zero components transverse to photon propagation~(i.e.~when~$\mathbf{E}\cdot\mathbf{B} \neq 0$).~Astrophysical magnetic fields are natural laboratories to search for ALPs through the observable effect that photon--ALP conversion imprints on electromagnetic radiation.

Over the past decade, the ALP parameter space has been explored both with laboratory experiments exploiting controlled magnetic fields and with astrophysical observations leveraging $B$-fields naturally occurring in cosmic environments.~As reviewed extensively in \cite{chadha-day_review_2022,ohare_2024_review,ringwald_2024_reviewaxions}, astrophysical observations have yielded some of the most stringent constraints to date on the photon–ALP coupling for ALPs with masses of~$m_\mathrm{a}\lesssim10^{-9}~\mathrm{eV}$.~These constraints generally exploit either the suppression of photon flux due to resonant conversion into ALPs as photons travel through cosmic $B$-fields,~or the absence of spectral signatures attributable to photon--ALP conversion.~They also illustrate the ability of astrophysical systems to probe regions of the ALP parameter space that are otherwise currently inaccessible to laboratory experiments \citep{raffelt_1990_astro_i,raffelt_2008_astro_iiqa}.

\subsection{Galaxy clusters as efficient ALP laboratories.}
\label{subsection:subsec1.1}
\noindent Among various astrophysical environments,~clusters offer particularly promising laboratories to search for very-light ALPs ($m_\mathrm{a}\lesssim 10^{-12} \ \mathrm{eV}$).~Clusters are the largest gravitationally bound structures in the Universe and are permeated by the intracluster medium (ICM)~--~a hot, diffuse plasma threaded by magnetic fields.~Here, we exploit the notion that as X-ray photons propagate through the magnetized ICM, photon-ALP mixing can induce energy-dependent modulations in the intrinsic photon spectrum.~The amplitude and energy-dependent structure of these spectral distortions depend on the ALP mass \ma\ and coupling strength \gag, the ICM $B$-field strength and configuration, and the ICM thermal properties across the cluster volume.

\defcitealias{reynolds_2020}{R20}
\defcitealias{sisk-reynes_2022}{SR22}

The X-ray emission of active galactic nuclei (AGN) hosted by massive clusters is particularly well suited to the exploration of the parameter space of very-light ALPs through the identification -- or lack thereof -- of spectral signatures due to photon--ALP conversion as intrinsic X-ray AGN photons traverse the magnetized ICM.~To date, some of the tightest astrophysical constraints on the photon--ALP coupling for generic very-light ALPs (that is,~\textit{not}~requiring that these ALPs comprise part of or the entirety of the DM in the Universe)~leverage the nondetection of these distortions in deep \axaf/Grating observations of two exceptionally well-suited cluster-hosted AGN: \ngc, at the center of the Perseus cluster, presented by \citet[][\citetalias{reynolds_2020} hereinafter]{reynolds_2020}; and the extremely bright AGN \sourceshortname,~presented by \citet[][\citetalias{sisk-reynes_2022} hereinafter]{sisk-reynes_2022}, hosted by another massive cooling-core galaxy cluster.

The \citetalias{reynolds_2020} analysis used 490 ks of \axaf/High-Energy Transmission Grating (\axaf/HETG) observations.~The~\citetalias{sisk-reynes_2022}~analysis combined 470 ks of \axaf/Low-Energy Transmission Grating (\axaf/LETG)~and 100 ks of \axaf/HETG observations.~These studies have excluded all photon--ALP coupling strengths \gag$ > (6.3-8)\times10^{-13} \ \mathrm{GeV}^{-1}$ for all light masses $m_\mathrm{a} < 10^{-12} \ \mathrm{eV}$ at the 99.7\% level based on the nondetection of ALP--induced spectral distortions.~Previously,~other bounds on the parameter space of very-light ALPs from the same or other cluster-hosted AGN had excluded all coupling strengths $g_\mathrm{a\gamma} > 10^{-12} - 10^{-11} \ {\mathrm{GeV}}^{-1}$~for similar masses~\citep{wouters+brun_2013,berg_2017_ngc1275,conlon_2017,marsh_2017_m87,schallmoser_2022}.

\subsection{Importance of ICM $B$-field modeling.}
\label{subsection:subsec1.2}

\noindent The strength and morphology of the ICM $B$-field are key ingredients in deriving the above constraints.~This is because the predicted photon--ALP conversion probability depends on the ICM $B$-field structure along the line-of-sight (as introduced in detail in Section \ref{sec:sec2}).~Observational constraints on the ICM $B$-field strength and its possible distribution of coherence lengths are primarily obtained using radio observations of galaxy clusters, particularly via Faraday Rotation Measures (RM), and provide a critical empirical basis for ICM field models employed in state-of-the-art ALP searches with cluster fields.~Much previous research has adopted a simplified cell-based approach,~allowing realizations of the $B$-field components perpendicular to the line-of-sight to be generated from an empirically inferred $B$-field profile.

Although concerns have been raised regarding the assumptions of cell-based models for the ICM $B$-field \citep[as discussed in detail by][]{marsh_fourier_2022}, \citet{matthews_2022} recently quantified the differences between ALP constraints inferred using cell-based and Gaussian Random Field (GRF) approaches.~Specifically,~\citet{matthews_2022}~found that, for $m_\mathrm{a}\lesssim 10^{-12} \ \mathrm{eV}$,~the GRF-inferred vs.~cell-based-inferred constraints differ only marginally by $\sim 0.1- 0.3 \ \mathrm{dex}$ in \gag, thus suggesting that the inferred bounds on very-light ALPs are relatively robust between these two approaches.~Although beyond the scope of this work,~we note that GRF models are also widely used in ALP searches leveraging the ICM and are usually constructed to satisfy the divergence-free condition whilst departing from the assumption of Gaussianity,~and are thus characterized by featureless $B$-fields that lack large-scale coherent structures~\citep{marsh_fourier_2022}.

However, both cell-based and GRF models rely on simplified descriptions of the ICM magnetic field and may have important physical limitations.~First,~cell-based models do not generally enforce the divergence-free condition, $\nabla \cdot \textbf{B} = 0$.~In addition, both approaches may fail to capture the full complexity of the magnetic field structure in the ICM arising from magnetohydrodynamic (MHD) turbulence.~Thus, the statistical properties and spatial correlations of the ICM $B$-field -- including departures from Gaussianity and the presence of large-scale coherent structures -- may not be adequately represented.

The need for a more realistic ICM magnetic field model is strongly motivated by~\citet{carenza_2023}, who used MHD simulations of externally driven turbulence in an~$L = 200 \ \mathrm{kpc}$~box and found that the resulting photon--ALP conversion probabilities exhibit high-energy tails that are not captured by either cell-based or GRF models (e.g.~see their Figure 2).~If true in a more astrophysically-motivated MHD simulation of a galaxy cluster,~the findings of \citet{carenza_2023} therefore suggest that conventional cell-based prescriptions may underestimate photon--ALP mixing in a similar regime.

\defcitealias{sisk-reynes_2023}{SR23}

\subsection{This work.}
\label{subsection:subsec1.3}

\noindent With its enhanced collecting area and exquisite spectral resolution (representing a~$\gtrsim $$ 100\times$~improvement on both parameters from \axaf/Gratings),~the \newathena\ X-ray Observatory \citep{cruise_2025_newathena}~is positioned to revolutionize astrophysical searches for very-light ALPS (masses \ma~$<10^{-12} \ \mathrm{eV}$).~Building on previous sensitivity forecasts for \athena\ \citep{conlon_athena_2018,sisk-reynes_2023,Zhou_2026}, we investigate the ability of \newathena\ to constrain the photon–ALP coupling through the nondetection of ALP-induced spectral modulations in the X-ray emission of the cluster-hosted AGN \ngc.~We adopt a simulated $t=200 \ \mathrm{ks}$~of exposure for a direct comparison with the most recent and comprehensive \athena\ sensitivity forecasts based on this AGN \citep[][\citetalias{sisk-reynes_2023} hereinafter]{sisk-reynes_2023}~while also leveraging the extensively studied $B$-field properties of the Perseus cluster. 

\defcitealias{dominguez-fernandez_2024}{DF24}

\begin{figure}[htbp!]
    \centering
    \includegraphics[width=.9\columnwidth]{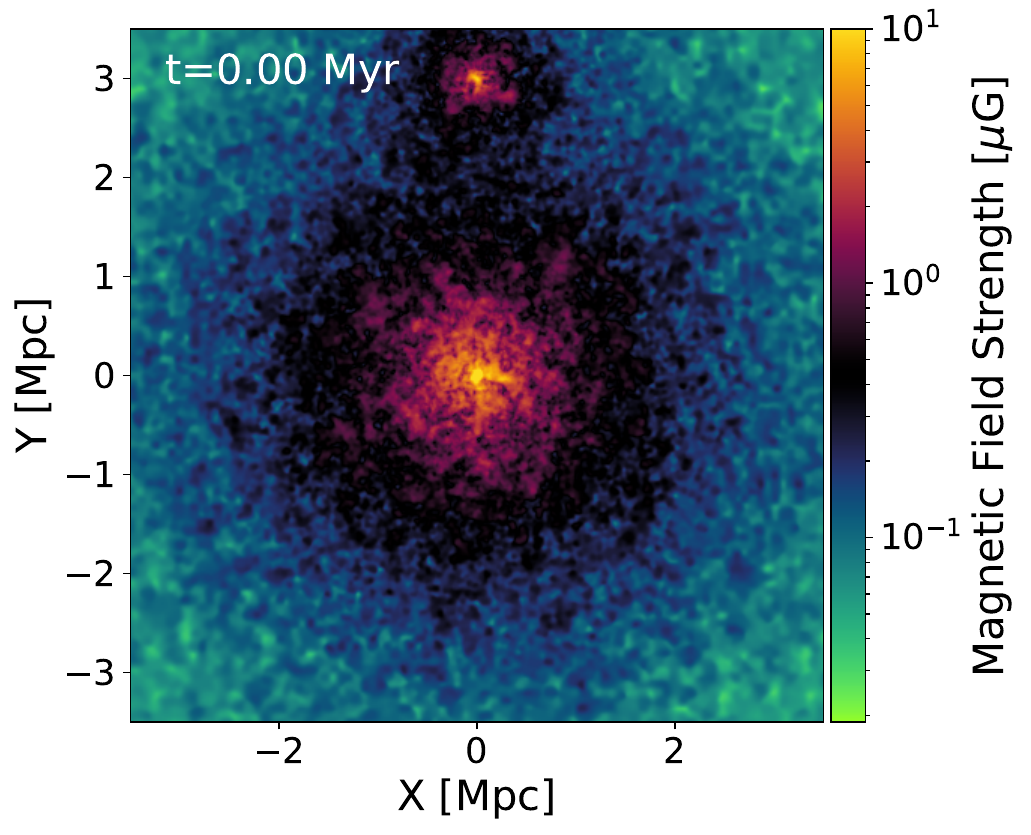}
    \includegraphics[width=.9\columnwidth]{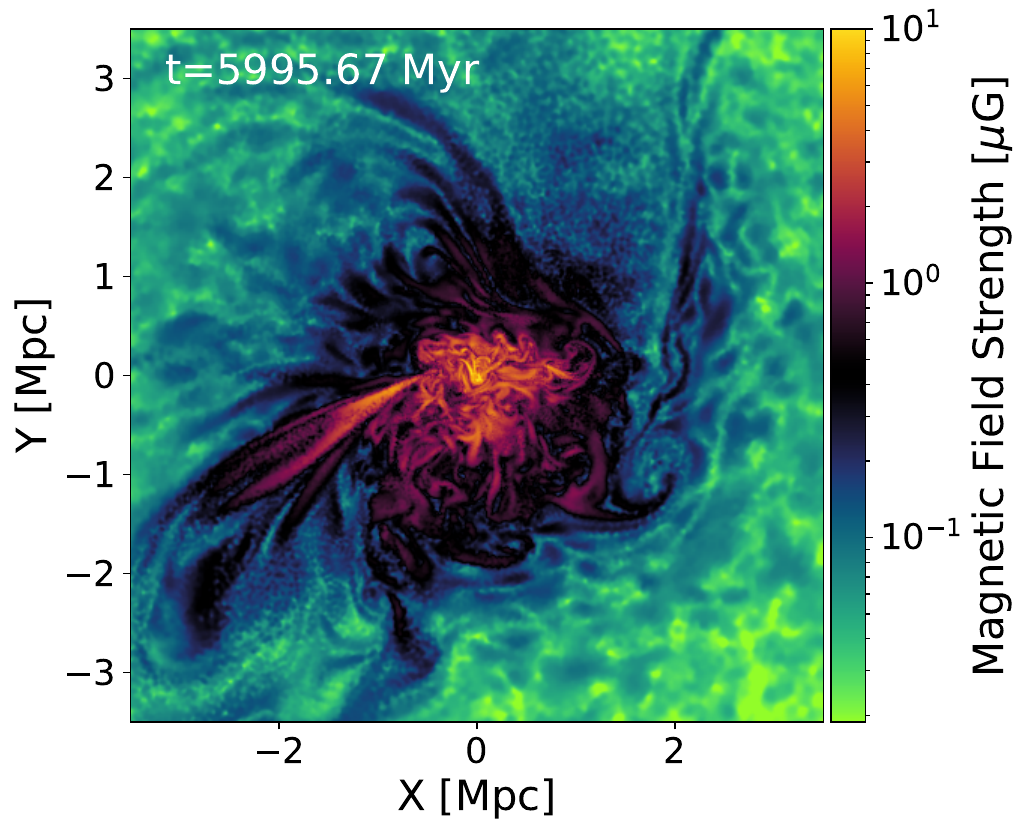}
    \includegraphics[width=.9\columnwidth]{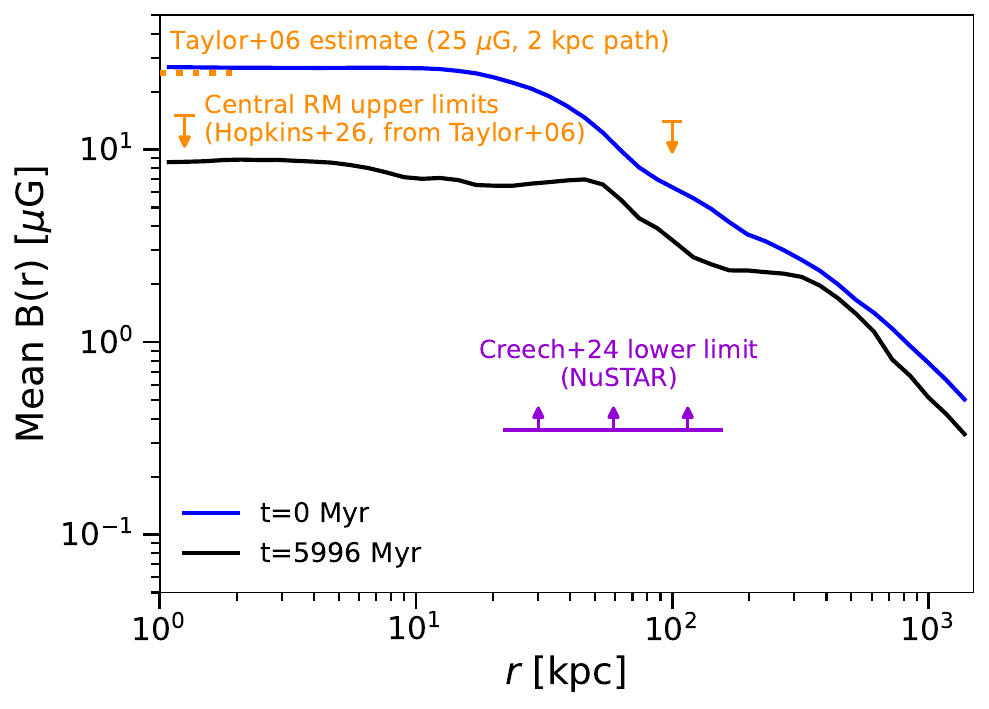}
    \caption{
    \textit{Upper and middle panels:~}Projection maps of the density-weighted magnetic field of the two simulated galaxy clusters employed in this work, before and after merging,~taken from the idealized MHD simulation of \citetalias{dominguez-fernandez_2024}.~These maps illustrate that complex patterns are present from the twisting and shearing of the field lines during the dynamical evolution of the merger.~The top panel shows the initial condition ($t=0$) and the bottom panel shows the merger at an evolved epoch ($t\sim 6$ Gyr) once the core of the secondary cluster is almost destroyed. \textit{Lower panel:~}Corresponding volume-weighted mean magnetic field strength as a function of radius at $t=0$ (blue) and $t\sim 6 \ \mathrm{Gyr}$ (black).~Observational constraints for the Perseus cluster are also shown:~the central estimate of \citet{taylor_2006} derived from RM observations (dotted orange line);~the upper limits derived from the same RM data from \citet[]{2026arXiv260508349H}~(orange arrows);~and the \nustar\ lower limit of \citet{2024ApJ...965...33C} (purple).
    }
    \label{fig:projected_maps}
\end{figure}

In parallel,~we derive plausible magnetic field realizations of the ICM field using a magnetohydrodynamic (MHD) simulation of an idealized binary cluster merger \citep[][\citetalias{dominguez-fernandez_2024} hereinafter]{dominguez-fernandez_2024}.~Ours is the first study to quantitatively and qualitatively explore the ALP parameter space using realistic MHD simulations of the ICM that are able to capture the non-Gaussianities present therein while simultaneously comparing with widely employed cell-based models for the Perseus cluster.~In our MHD exploration, we consider two snapshots representing dynamically distinct stages of the merger~(Figure~\ref{fig:projected_maps}).~This allows us to indirectly explore how changes in the dynamical state of the merger affect the predicted photon--ALP mixing and resulting constraints.~We note that a full study of photon--ALP propagation with these MHD models using the perturbative Fourier formalism of \citet{marsh_fourier_2022} in the regime of small-amplitude spectral distortions is beyond the scope of this work and will be discussed in \citealt{hiscocks+inprep}.

Finally,~we explore the broader theoretical implications of our projected \newathena\ bounds on very-light ALPs for string theory and ALP DM frameworks.~Our constraints on \gag\ do not require ALPs to constitute any fraction of the cosmological DM abundance.~Therefore,~\newathena\ X-ray observations of multiple AGN embedded in clusters or located behind clusters offer a unique opportunity to probe ALPs independently of their contribution to DM, while potentially placing stringent constraints on ALP DM at masses \ma~$\approx 10^{-13} -10^{-12} \ \mathrm{eV}$ by combining observations from several sources \citep[following recent methods applied to AGN observed by \textit{Fermi};][]{malyshev_2025_nature}.

\subsection{Paper structure.}
\label{subsection:subsec1.4}

\noindent Section \ref{sec:sec2}~summarizes the equations governing photon--ALP mixing and describes how they are used to predict the energy-dependent spectral signatures associated with a given ALP mass \ma, coupling strength \gag,~and ICM field configuration.~In Sec.~\ref{sec:sec3}, we introduce the MHD simulation of the cluster merger employed and describe our ray-tracing procedure from which we draw a set of one-dimensional sightlines for each value of \gag\ considered at each of the two snapshots.~Sec.~\ref{subsection:4.1} summarizes our methodology.~Sec.~\ref{subsection:subsec4.2} introduces our simulated \newathena\ spectrum of \ngc\ with an exposure of 200 ks and our best-fit astrophysical model fitted to this spectrum.~Sec.~\ref{subsection:subsec4.3}~outlines the four cell-based $B$-field prescriptions used to compute photon--ALP conversion probabilities across a wide range of ALP parameters.~Secs.~\ref{sec:sec5} and \ref{sec:sec6} present our results and discussions,~and both are summarized in Sec.~\ref{sec:sec7}.

\section{Framework for solving photon--ALP conversion}
\label{sec:sec2}

\subsection{The Schr\"odinger-like equation.}
\label{subsection:subsec2.1}
\noindent Starting from the photon--ALP interaction Lagrangian term in Equation~\ref{equation:lagrangian_01}, the equations of motion can be derived for a given photon--ALP coupling strength \gag.~In the relativistic regime considered here, where \ma~$<< E$ and \beamenergy\ denotes the photon energy, the propagation equation reduces to a Schr\"odinger-like equation governed by a mixing matrix that contains both diagonal and off-diagonal terms.~For a detailed derivation, we refer to Section II.E of \citet{deAngelis_2011}.~The diagonal terms depend on the ALP mass, \ma, and the properties of the medium that the photon is traversing~--~namely, its plasma frequency, \omegapl.~The off-diagonal terms in this matrix describe the phenomenology of photon--ALP mixing and their amplitudes are $\propto$~\gag~$B_\perp/2$, where $B_\perp$ is the component of the magnetic field perpendicular to the direction of photon propagation.~Furthermore,~we can ignore RM terms since these terms scale as~$\sim E^{-2}$~and are thus negligible at X-ray energies.

\subsubsection{Solution for a simplified magnetic field geometry.}
\label{subsubsection:subsubsec2.1.1}

\noindent It is instructive to solve the Schr\"odinger-like equation in a simplified scenario for photons traversing a uniform magnetic field, $B$.~For photons traveling along the $z$-axis, only the transverse components of the magnetic field contribute to photon--ALP mixing.~In this scenario,~the photon--ALP mixing probability for an initially $x$-polarized photon beam after traversing a distance $L$~can be found analytically as:

\begin{equation}
P_\mathrm{\gamma_x \rightarrow a}
=
\frac{1}{1+{\theta}^{-2}}
\sin^2\left(
\Delta_{\mathrm{eff}}\sqrt{1+\theta^{2}}
\right),
\label{equation:002_conversion_probability}
\end{equation}

\noindent where
\begin{equation}
\begin{aligned}
\theta &=
\frac{2~B_\perp~E~g_\mathrm{a\gamma}}{{m_\mathrm{a}}^{2} -{\omega_\mathrm{pl}}^{2} },
\qquad
\Delta_{\mathrm{eff}} = \frac{({m_\mathrm{a}}^2 - \omega_\mathrm{pl}^2)~L}{4E},
\end{aligned}
\label{equation:0021_definitions_for_prob}
\end{equation}

\noindent and where we have employed natural units ($\hbar = c = 1$) and ${m_\mathrm{eff}}^2 = {m_\mathrm{a}}^{2} - {\omega_\mathrm{pl}}^{2}$~is the effective photon mass.~The plasma frequency is given by ${\omega_\mathrm{pl}}^2 =4\pi\alpha_\mathrm{EM}n_\mathrm{e}/m_\mathrm{e}$, where $n_\mathrm{e}$ is the electron number density, $\alpha_\mathrm{EM}$ is the fine-structure constant, and $m_\mathrm{e}$ is the electron rest-mass energy.

Equations \ref{equation:002_conversion_probability}--\ref{equation:0021_definitions_for_prob}~illustrate that,~if in a suitable location of parameter space, photon--ALP mixing will induce energy-dependent distortions with an amplitude scaling as $\sim (g_\mathrm{a\gamma}~B_\perp~L)^2$ for a given a set of parameters, \{\ma,~\gag,~$L,~n_\mathrm{e}$\}.~Furthermore,~at a fixed beam energy \beamenergy,~the mixing probability will also oscillate as a function $L$.~A visualization showing how Eq.~\ref{equation:002_conversion_probability}~changes as these parameters vary is accessible on \href{https://github.com/Henryh1510/AxionMixingProbability/blob/main/mixingGIF.gif}{this Github repository}.

In this work, we focus exclusively on the `massless or very-light ALP regime', where $m_\mathrm{a} \lesssim \omega_\mathrm{pl}$.~The ICM plasma frequency may reach $\sim 10^{-12}$~--~$10^{-11}~\mathrm{eV}$ at the centers of rich, cool-core clusters.~At masses $m_\mathrm{a} \gtrsim \omega_\mathrm{pl}$,~photon--ALP mixing becomes increasingly suppressed due to the growing mismatch between the photon and ALP dispersion relations.~We note that the numerical framework for solving the photon--ALP propagation equations adopted include a conservative numerical treatment of resonant mixing (where $m_\mathrm{a} \approx \omega_\mathrm{pl}$), should resonances arise \citep[see Sec.~2.2 and Appendix B of][]{matthews_2022}.~Artifacts which may otherwise arise when the photon--ALP mixing propagation equation is solved at or near resonance are described in detail in  \cite{marsh_fourier_2022}.

\subsubsection{Generalized solution for an unpolarized beam.}
\label{subsubsection:subsubsec2.1.2}

\noindent While Eq.~\ref{equation:002_conversion_probability}~shows the conversion probability for an initially polarized photon beam, in this work,~we conservatively assume that the incident X-ray emission is unpolarized as given by:

\begin{equation}
P_\mathrm{\gamma\rightarrow a}
= \frac{1}{2}(P_\mathrm{\gamma_x\rightarrow a} + P_\mathrm{\gamma_y\rightarrow a});
\label{eq:003_conversion_unpolarized}
\end{equation}

\noindent where $P_\mathrm{\gamma_y\rightarrow a}$ denotes the mixing probability for an initially $y$-polarized photon beam,~whose expression is given similarly to Eq.~\ref{equation:002_conversion_probability}.~The resulting photon `survival' probability~$P_\mathrm{\gamma\rightarrow \gamma}$~is given by $P_\mathrm{\gamma\rightarrow \gamma} = 1 - P_\mathrm{\gamma\rightarrow a}$.

\subsection{Cell-based approach for the ICM magnetic field.}
\label{subsection:subsec2.2}

\noindent Cell-based models generally solve the photon--ALP mixing probability by computing the coupled Schr\"odinger-like equation along the line-of-sight iteratively by dividing it into cells of finite coherence length \citep[see Sec.~II.E of][]{deAngelis_2011}.~Within each cell, the components of the magnetic field perpendicular to the line-of-sight are randomly assigned, while the $B$-field strength and plasma frequency are determined from the assumed $B$-field and density profiles, where the former are typically inferred indirectly from radio and/or X-ray observations (as discussed in detail in \citetalias{sisk-reynes_2022}).~The solution obtained either at the midpoint or at an edge of each cell is then used as the initial state for the subsequent cell.

In addition,~multiple realizations of a single sightline are typically considered.~In each realization,~the transverse $B$-field orientations and coherence lengths are randomized across cells while preserving the assumed magnetic field profile.~Considering a sufficiently large number of such realizations (i.e.~$\gtrsim $200)~avoids biasing astrophysical ALP searches toward a specific $B$-field orientation perpendicular to the line-of-sight, since this is unconstrained by observations.~Typically,~the large-scale properties of the $B$-field are reproduced in all realizations,~such as their typical strengths ($\sim 10^{0-1} \ \mu\mathrm{G}$ at cluster centers) and coherence lengths \citep[$\sim 10^{0-1} \ \mathrm{kpc}$;][]{govoni+ferreti_2004,bonafede_2010_coma,vacca_2012}.

\begin{figure*}[htbp!]
    \centering
    \includegraphics[width=1.\textwidth]{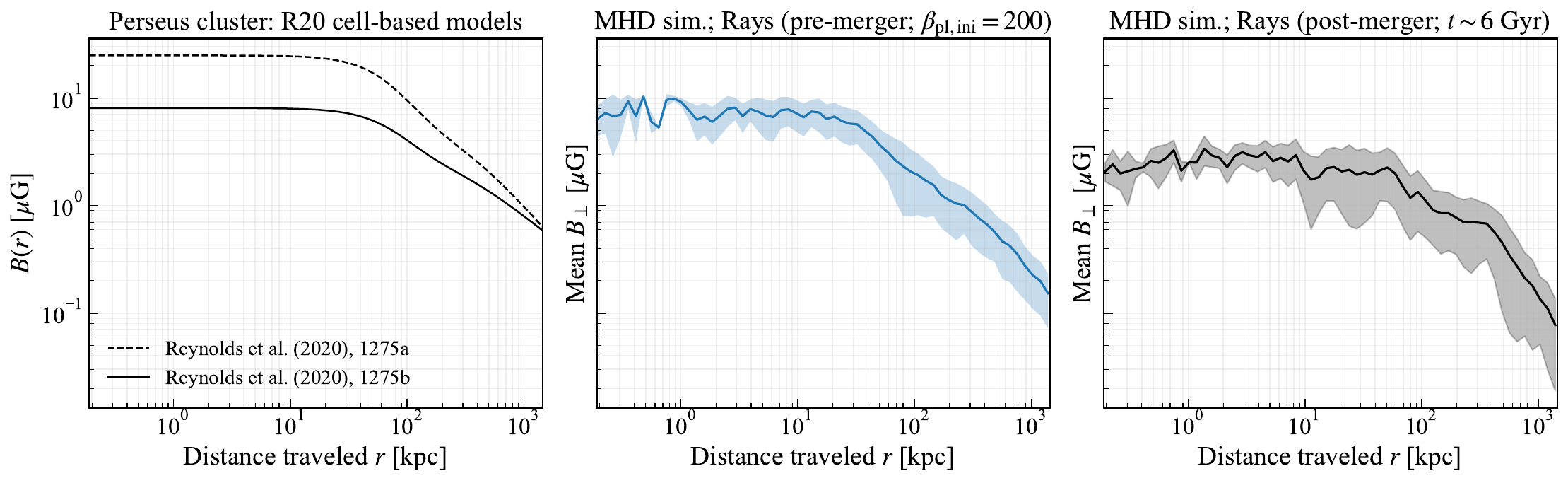}

    \caption{\textit{Left:}~$B$-field profile corresponding to the two literature cell-based models for the Perseus cluster employed in this work: \textit{Models A} and \textit{B} of \citetalias{reynolds_2020}.~\textit{Center} and \textit{Right}:~Perpendicular components of the $B$-field averaged over $\sim$$6\,700$ rays for $g_\mathrm{a\gamma} = 10^{-13} \ {\mathrm{GeV}}^{-1}$ for both snapshots.~The $B$-field perpendicular to the rays are obtained using the ray-tracing algorithm of \citet{konietzka_2025} as described in Section \ref{subsection:3.1}.~The shaded regions show the $1\sigma$ deviation from the mean.~The rays are propagated from the location at which the effective gravitational potential is minimum up to a maximum distance of 1.5 Mpc.~The effective volume-weighted magnetic field strength for both snapshots is shown in the third panel of Figure \ref{fig:projected_maps}.~Since the $B$-field components perpendicular along the rays are about $\sim$10 times lower than the former,~this strongly suggests that the cluster volume is undersampled by having only 216 rays (this is discussed further in Section \ref{subsection:6.2}).~Distances to the cluster center of 190 pc -- 1.45 Mpc are shown in all subpanels.}
    \label{fig:b_field_projections}
\end{figure*}

In addition to the two MHD models employed here,~we also consider two well-studied cell-based models for the Perseus cluster.~These are Models A and B of \citetalias{reynolds_2020},~which we refer to as \textit{1275a}~and~\textit{1275b},~respectively.

\subsection{Beyond cell-based models: Motivation for MHD.} 
\label{subsection:subsec2.3}

\noindent Recent studies \citep{schallmoser_2022, marsh_fourier_2022, carenza_2023, ning_2025_m82} have increasingly addressed the potentially important features of astrophysical magnetic fields for photon--ALP phenomenology that may not be captured by cell-based models.~Here, we seek to address these possible limitations by using an MHD simulation of a realistic galaxy cluster environment that incorporates non-Gaussian magnetic field structures arising from turbulence, shocks, and bulk motions \citep{vazza_2018,behara_2026}.

As outlined in Section~\ref{subsection:subsec1.2}, our work is strongly motivated by \cite{carenza_2023}, who simulated externally driven turbulence in an~$L=200~\mathrm{kpc}$ box and found that MHD models statistically predict stronger photon--ALP conversion probabilities than simplified one-dimensional prescriptions -- highlighting that both cell-based and GRF models may have limiting predictive power in predictions of photon--ALP mixing.~While \citet{carenza_2023}~effectively demonstrated the potential impact of MHD effects on photon--ALP mixing, their setup did not account for the stratification of the cluster atmosphere in its gravitational field or for radial variations in the magnetic field coherence length,~thus motivating further investigation of how more realistic ICM conditions may affect photon--ALP conversion predictions.

Beyond the two cell-based models, we also consider two more physically motivated prescriptions derived from the MHD simulation of a Perseus-like cluster merger, using two snapshots taken at different simulation times (Fig.~\ref{fig:projected_maps}).~Figure~\ref{fig:b_field_projections} compares the $B$-field strength across the cluster volume for these four field prescriptions.~For the MHD models,~this `volume' is represented by the set of rays along which the photon--ALP mixing problem is solved for each snapshot.~In these models, we use the actual $B_\perp$ values along each each ray to solve the ALP propagation equation,~thereby accounting for the underlying spatial variations in the magnetic-field component perpendicular to the photon propagation direction.~In Figure \ref{fig:b_field_projections},~the $B$-field values are interpolated onto a linearly spaced distance grid spanning $\sim 190 \ \mathrm{pc}$ to $1.45 \ \mathrm{Mpc}$.~This interpolation is performed separately for each of the \numberofrays\ rays in both MHD snapshots.

\section{Idealized MHD simulation of a realistic cluster merger}
\label{sec:sec3}

\noindent To investigate whether complex magnetic field structures generated by turbulence, shocks, and merger-driven flows can strengthen constraints on photon--ALP mixing, we use the idealized binary galaxy cluster merger simulations of \citetalias{dominguez-fernandez_2024}, specifically the \textit{R0p5~jetdir-x~50Myr~theta20} simulation listed in their Table~1.~The initial conditions follow the method introduced in \citet{zuhone_2011} and are described in detail by \citetalias{dominguez-fernandez_2024}.~The merger has a mass ratio of 1:2 and the primary cluster is a cool-core, Perseus-like cluster with a mass of $\approx 5.9 \times 10^{14} M_\odot$.~The simulation was run for a total of 9 Gyr.

The Perseus-like set-up closely follows \citet{2024ApJ...974..234B}, where the observed X-ray properties of Perseus are reproduced.~Specifically,~the total mass density is described by a super-Navarro-Frenk-White profile \citep[][]{2018MNRAS.476.2086L}, and the electron density by the sum of the $\beta$-model \citep[][]{1976A&A....49..137C} and the modified $\beta$-model of \citet{2006ApJ...640..691V}.~The free parameters of these profiles were chosen to closely match the observed radial profiles of Perseus from \citet{2013MNRAS.435.3111Z} and \citet{2014MNRAS.437.3939U}, with the remaining thermodynamic profiles following from hydrostatic equilibrium.~We refer the reader to \citet{2024ApJ...974..234B} and \citetalias{dominguez-fernandez_2024} for details on the parameters.

The simulation employed the moving-mesh code \arepo\ \citep{springel_2010,pakmor_2011}, which solves the MHD equations using a finite-volume method on an irregular Voronoi mesh.~In this simulation, the gas cells were
initialized with the same mass but are allowed to undergo mesh refinement and de-refinement during the simulation. The
reference mass resolution for the simulation used in our work is $8.6 \times 10^7 \mathrm{M}_{\odot}$, with the finest resolution reaching 0.8 kpc.~The initial magnetic field of each cluster is modeled as a GRF with a Kolmogorov power spectrum, normalized by an initial thermal-to-magnetic pressure ratio of $\beta_{\rm ini}=P_{\rm th}/P_{\rm B}=200$~\citep{brzycki+zuhone_2019}.~This value is motivated by \citet{2017MNRAS.468.2506W}, who found that an initial cluster-wide $\beta_{\rm ini} = 200$ value best reproduces the observed morphology of the sloshing cold front in Perseus, whereas stronger fields ($\beta_{\rm ini} = 100$) suppress the Kelvin-Helmholtz structures seen in the data.~During the merger, velocity shears and turbulence amplify and reshape the magnetic field through the stretching, twisting, and folding of field lines.~These processes generate complex magnetic field structures that may govern photon--ALP mixing.

Figure~\ref{fig:projected_maps} shows projections of the density-weighted magnetic field along the simulation's $z$-axis at two representative snapshots:~one representing the earlier (dynamically undisturbed) state,~and $t_1\sim 6 \ \mathrm{Gyr}$,~representing a later stage once the two clusters have merged.~Figure \ref{fig:projected_maps} also shows the two average $B$-field profiles for both snapshots.~For comparison, we include observational constraints for the Perseus cluster, as follows. \citet{taylor_2006} measured RMs of about $6\,500$--$7\,500~\mathrm{rad\,m^{-2}}$ toward the jet of 3C~84.~Assuming that the RM originates in the ICM and an electron density of $0.3~\mathrm{cm^{-3}}$, a path length of $2~\mathrm{kpc}$ and a constant field orientation, they derived a $B$-field strength parallel to the sightline of $15\,\mu\mathrm{G}$.~This corresponds to an approximate $B$-field strength of $\sim 25\,\mu\mathrm{G}$~(shown as a dashed orange line).~\citet{2026arXiv260508349H} used the same RM to set upper limits on the field at different radii, shown as orange arrows, assuming that all of
the RM arises on large scales, with the electron density profile of their cosmic-ray inverse-Compton model and random field orientations (shown in orange).~Finally, \citet{2024ApJ...965...33C} combined their \nustar\ upper limit on the inverse-Compton flux with the radio mini-halo flux from \citet{2021ApJ...911...56G} to derive a global lower limit (shown in purple).

Comparing the sensitivity to ALPs for both these snapshots allows us to investigate how the evolution of the ICM field structure affects photon--ALP conversion before and after the merger of the two cluster cores.~Specifically, the post-merger snapshot additionally allows us to indirectly test whether the presence of the large-scale filamentary structure shown in Figure \ref{fig:projected_maps} enhances the photon--ALP mixing probability, as one may anticipate from \citet{carenza_2023}.

\subsection{Ray-tracing.}
\label{subsection:3.1}
\noindent We trace one-dimensional sightlines (hereinafter,~`rays') through the simulated ICM, restricting the rays to a sphere of radius 1.5 Mpc centered on the location of the gravitational potential minimum (representing the cluster's center and roughly its virial radius).~This setup approximates the magnetic field environment encountered by photons propagating from an AGN located at the cluster center.~To extract one-dimensional magnetic field realizations, we employ the ray-tracing algorithm of \citet{konietzka_2025}, which computes the path length through each intersected cell of the underlying irregular Voronoi mesh.~Each ray is thus represented by a sequence of segments, with the exact $B$-field components perpendicular to the ray, as well as the electron number density ($n_\mathrm{e}$),~evaluated at the midpoint of each segment.

We select \numberofrays\ rays from each of the two snapshots for each value of \gag\ considered (thus, yielding $\sim 6\,700$ rays in total for the 31 discrete values of $g_\mathrm{a\gamma}$~considered when performing spectral fitting; see \textit{Step 3} of Section \ref{subsection:4.1}).~This allows us to compare photon--ALP conversion across the two dynamical states of the cluster merger and to investigate how the evolution of the magnetic field structure affects the photon--ALP conversion probability.~For each of the \numberofrays\ rays per value of \gag,~the photon--ALP propagation equation is solved along each ray from the location of the gravitational potential minimum up to roughly~$r=1.5~\mathrm{Mpc}$~from that location.~This is analogous to the typical $r=0-1.5 \ \mathrm{Mpc}$ distance photons traverse in cell-based models used in the literature.~In our MHD $B$-field prescriptions,~the true underlying transverse magnetic field components and corresponding electron number density profiles extracted along each ray are used as inputs to our custom magnetic field model implementation within \alpro~(shown in Figure \ref{fig:b_field_projections}).~The \alpro\ software numerically computes the photon survival and photon--ALP conversion probabilities for an initially unpolarized photon beam (Equation~\ref{equation:002_conversion_probability}) by solving the coupled Schr\"odinger-like equation along each cell~(Sec.~\ref{sec:sec2}).

\section{Methodology}
\label{sec:sec4}

\noindent We now outline the workflow adopted to derive projected constraints on ALPs from a simulated \newathena/X-IFU observation of \ngc.~These constraints are presented and discussed in Section \ref{sec:sec5}.~

  \subsection{Bayesian approach to computing posteriors on ALPs.}
\label{subsection:4.1}
\noindent Our methodology is described in detail in Section 4 of \citetalias{sisk-reynes_2022}~and in Sections 4 of \citetalias{sisk-reynes_2023}.

\begin{itemize}

\item \textit{Step 1:~Simulate the X-ray spectrum.}~We simulate a \newathena/X-IFU observation of \ngc\ with a `clean' exposure of $t=200~\mathrm{ks}$, matching the exposure adopted in the earlier \athena\ study of \citetalias{sisk-reynes_2023}.

\item \textit{Step 2:~Establish the fiducial astrophysical model.}~We fit an astrophysical model to the simulated spectrum,~restricting the spectral analysis to the 1--10 keV energy band.~The resulting best-fit model (shown in Figure \ref{fig:astrophysical_model})~serves as our `fiducial', ALP-free model against which the models incorporating photon--ALP mixing are compared.~The goodness-of-fit of this fiducial astrophysics-only spectral model corresponds to its reduced Cash statistic,~$C/\mathrm{dof}$.~Here,~$C$ is the Cash statistic -- suitable to describing Poisson-distributed data \citep{cash_1979} -- and `dof' denotes the number of degrees of freedom.~As described in Section 4 of \citetalias{sisk-reynes_2022},~the underlying posterior probability $p$ associated with this fiducial model follows $p\propto \exp [ -C/\mathrm{dof}]$.~We note that we purposely restricted our analysis to the 1--10 keV energy band, adopting a more conservative approach than \citetalias{sisk-reynes_2023}, who considered the broadband range 0.1--12 keV.~Here, we exclude the lower-energy band (0.1--1 keV) since, in practice, AGN spectra in this band may be affected by astrophysical spectral complexities~(e.g.~the soft excess and/or warm absorbers) which may be predominant at soft X-ray energies.~The exclusion of the 10--12 keV is not expected to impact our projections significantly,~given the drop in the \newathena\ collecting area at those energies.~The simulated spectrum is shown in Figure \ref{fig:astrophysical_model}.

\vspace*{-.5cm}
    \begin{figure}[htbp!]
        \centering
        \includegraphics[width=0.49\textwidth]{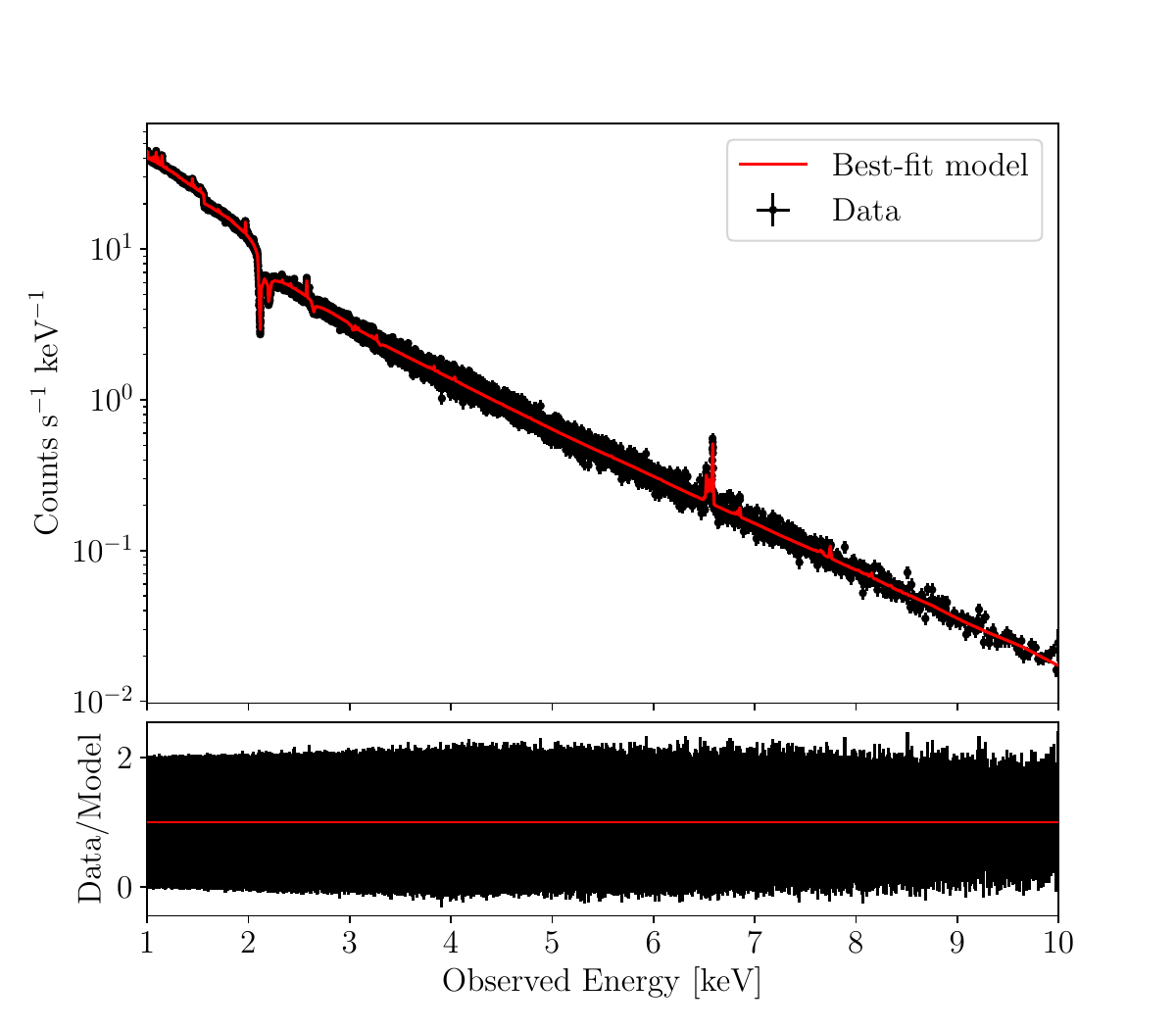}
        \caption{\textit{Top}:~Simulated \newathena/X-IFU spectrum of \ngc~with a 200 ks exposure with a \texttt{tbabs*(po+bvvapec)}~model (as described in Section \ref{subsection:subsec4.2}).~Several emission lines attributed to the ICM are immediately noticeable,~particularly~\fetwentysix\ in the 6--7 keV band.~The red, solid line shows our best-fitting model to the simulated data.~\textit{Bottom:}~Energy-dependent residuals resulting from fitting the simulated data with our best-fitting astrophysical model.~Our Bayesian technique to computing posteriors on ALPs (described in Section \ref{subsection:4.1}) addresses whether these residuals may statistically be attributable to photon--ALP distortions.~In both panels, the data are binned so that all spectral bins contain a maximum of 50 photons at a minimum significance of $10\sigma$.~Note that our search for ALPs (Section \ref{subsection:4.1}) is performed on the unbinned data.}
        \label{fig:astrophysical_model} 
    \end{figure}

\item \textit{Step 3:~Compute photon--ALP conversion probabilities.}~For a given photon--ALP coupling strength \gag\ and for a given a realization of the ICM magnetic field for each of the four field prescriptions considered,~we calculate the energy-dependent photon--ALP conversion probabilities using the \alpro\ software.~These calculations are performed for $m_\mathrm{a}=10^{-14}~\mathrm{eV}$, representative of the `massless ALP' regime considered here.~We consider 31 distinct values of \gag, uniformly spaced in logarithmic space, spanning~$\mathrm{log}(g_\mathrm{a\gamma}/{\mathrm{GeV}}^{-1})\in [-14,-11]$ with 0.1 dex spacing.~Each conversion probability is computed across the energy range 0.1--15 keV using linearly spaced bins with $\sim$$ 1 \ \mathrm{eV}$ sampling.~We consider four different prescriptions for the ICM magnetic field (two cell-based and two MHD models, as introduced in Sec.~\ref{subsection:subsec4.3}).~Figure~\ref{fig:survivals} shows representative conversion probabilities for different values of \gag\ for each prescription~(discussed in Sec. \ref{sec:sec6}).

\item \textit{Step 4:~Fit the ALP-modulated spectra.}~For each $B$-field prescription and realization, we fit the simulated \newathena/X-IFU spectrum from \textit{Step 1} with an astrophysical model modified by the corresponding energy-dependent photon survival probability in the energy range 1--10 keV.~We record its resulting goodness-of-fit statistic ($C$) and compare it with that obtained for the fiducial astrophysical model in \textit{Step 2}.~This procedure is repeated across the explored values of \gag\ and for each of the \numberofrays\ magnetic field realizations considered within each cell-based prescription.

\item \textit{Step 5: Construct the posterior distributions.}~Following the Bayesian framework introduced in Section 4 of \citetalias{sisk-reynes_2022} and Section 4 of \citetalias{sisk-reynes_2023}, we use the differences in the $C$-statistic of each ALP model relative to the fiducial astrophysical fit to construct its relative likelihood.~The underlying posterior probability $p$ of a given ALP model (for a given \ma,~\gag,~$B$-field prescription and realization)~can be parametrized as $p \propto \exp[-(C-C_\mathrm{fid})/\mathrm{dof}]$,~where $C_\mathrm{fid}$ is the reduced $C$-statistic of the fiducial astrophysical model of \textit{Step 2}.~We then marginalize over the \numberofrays\ magnetic field realizations in each cell-based model, and over the 216 rays per \gag\ value in each MHD model.~The resulting marginalized likelihood is combined with the adopted prior on \gag\ and normalized over the explored mass range to obtain the posterior distribution.~Following \citetalias{sisk-reynes_2023},~we assume that the resulting conversion probabilities remain approximately independent of ALP mass throughout the interval $10^{-30}\leq m_\mathrm{a}\leq10^{-12}~\mathrm{eV}$.~Therefore,~we extend the constraints obtained at $m_\mathrm{a}=10^{-14} \ \mathrm{eV}$ across this range.

\item \textit{Step 6:~Derive projected constraints on very-light ALPs}.~We extend the posterior distributions down to
$\log(g_\mathrm{a\gamma}/\mathrm{GeV}^{-1})=-19$,
adopting the posterior value at
$\log(g_\mathrm{a\gamma}/\mathrm{GeV}^{-1})=-14$
as a reference throughout this low \gag\ regime.~This approximation is justified by the negligible amplitude
of the ALP-induced spectral modulations at such coupling strengths,~making them effectively indistinguishable from statistical fluctuations in the simulated data (Figure \ref{fig:astrophysical_model}).~We then calculate the cumulative posterior probability
as a function of \gag\ and identify the coupling strengths corresponding to the 95\% and 99.7\% Bayesian credible
upper limits.~These limits quantify the range of ALP couplings compatible with the simulated ALP-free spectrum at the corresponding credibility level.~Under the effectively massless approximation adopted in \textit{Step 3},~the resulting upper limits are
assumed to remain constant throughout the mass range
$10^{-30}\leq m_\mathrm{a}\leq10^{-12}~\mathrm{eV}$,~defining the projected limits shown in
Figure~\ref{fig:exclusion}.

\end{itemize}

\begin{figure*}[htbp!]
    \centering
    \includegraphics[width=.60\textwidth]{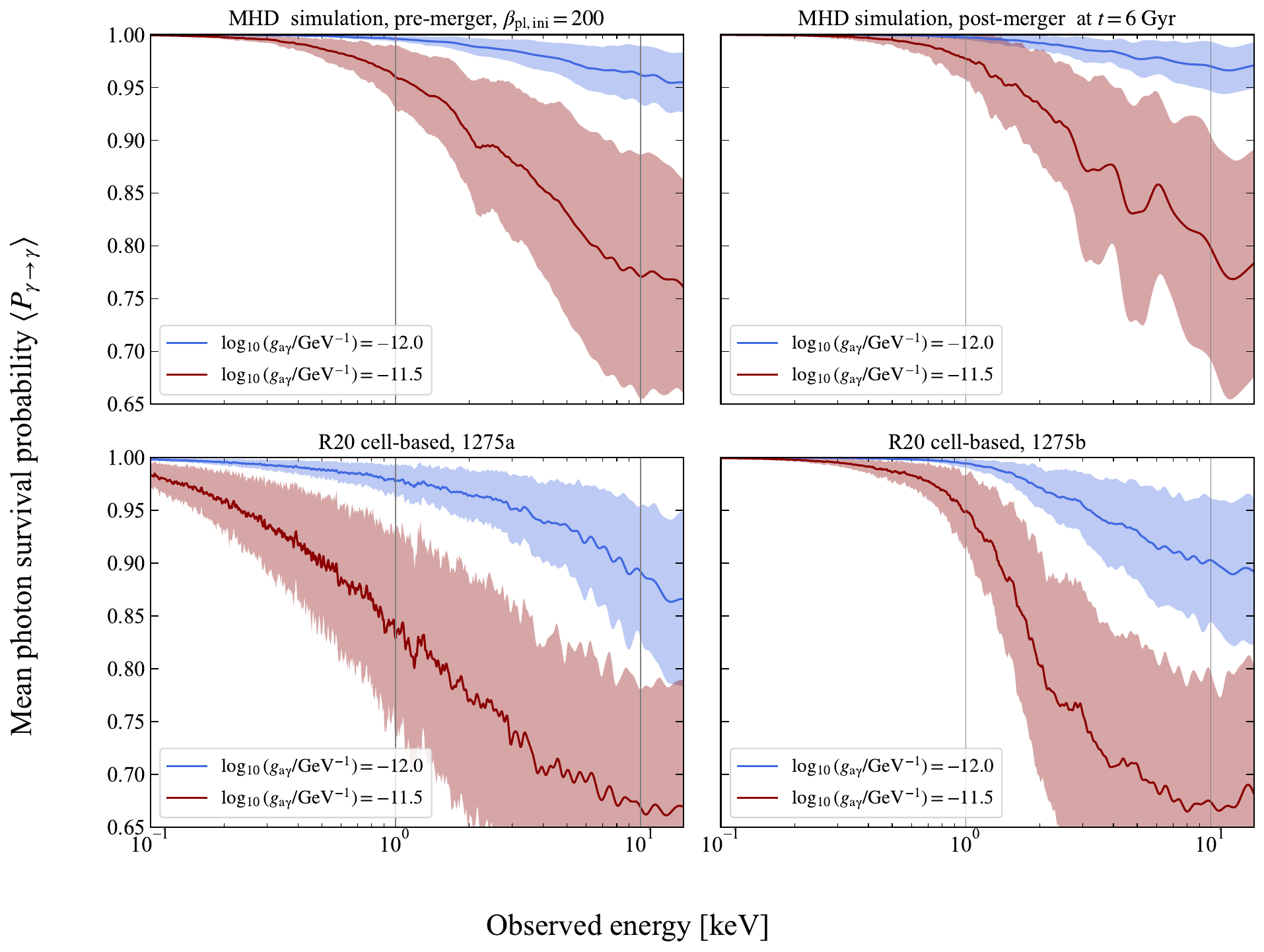}
\caption{Photon survival probabilities for an initially unpolarized photon beam propagating through the ICM, as predicted by the four magnetic field prescriptions considered in this work, for two distinct values of the photon--ALP coupling strength \gag.~These are shown over the 0.1 -- 15 keV range, our spectral fits are performed on the 1 -- 10 keV observed range (Section \ref{subsection:4.1}), marked by the vertical gray lines.~Solid lines show the mean survival probabilities, calculated following Equation~\ref{eq:003_conversion_unpolarized} and averaged over \numberofrays\ magnetic field realizations or rays, while shaded regions indicate the corresponding $1\sigma$ scatter.~\textit{Top}:~Predictions from the two MHD simulations.~\textit{Bottom}:~Predictions from the two literature cell-based models.~The latter exhibit more rapid, irregular spectral oscillations and substantially larger cell-to-cell scatter than the MHD simulations, potentially reflecting the stochastic assignment of transverse magnetic field components along the line-of-sight.~The localized features apparent in the MHD-inferred field models 
suggest that photon--ALP conversion may also be sensitive to coherent, large-scale $B$-field structures not adequately represented by conventional cell-based prescriptions.~The two values of \gag\ considered here are projected to be excluded from a 200 ks \newathena/X-IFU observation of \ngc\ by all four $B$-field prescriptions.
\label{fig:survivals}
}
\end{figure*}

\subsection{Simulated \newathena\ observations of \ngc.}
\label{subsection:subsec4.2}

\noindent \ngc\ is a particularly interesting cluster-hosted AGN as its X-ray spectrum has been extensively studied,~e.g.~recently by \axaf/HETG observations \citepalias{reynolds_2020}, and it has been among the most widely investigated AGN in searches for photon--ALP mixing in the X-ray and gamma-ray bands (Figure \ref{fig:exclusion}).~

We simulate a \newathena/X-IFU spectrum of \ngc\ using the same fiducial astrophysical model presented in Sections 3.1 and 3.3 of \citetalias{sisk-reynes_2023}.~We simulate a 200 ks observation using the \texttt{fakeit} command in \xspec, adopting the response matrix and area response files \texttt{new\_athena\_xifu\_mar\_v2\_4eV\_gaussian.rmf} and \texttt{new\_athena\_xifu\_mar\_v2\_4eV\_gaussian.arf}, respectively.~The simulated spectrum is grouped so as to have at least one count per spectral bin.

Following \citetalias{sisk-reynes_2023},~we adopt a spatially flat ($\Omega_k=0$)~$\Lambda$CDM cosmology, with $H_0=70~\mathrm{km~s^{-1}~Mpc^{-1}}$, $\Omega_\mathrm{m}=0.3$, and $\Omega_\Lambda=0.7$.~We assume a Galactic hydrogen column density of $N_\mathrm{H}=1.32\times10^{21}~\mathrm{cm^{-2}}$~and adopt their same elemental abundances. 

The fiducial spectral model we adopt (whose free parameters are listed in Table 1 of \citetalias{sisk-reynes_2023}) is \texttt{tbabs*(po+bvvapec)}.~Here,~\texttt{tbabs} accounts for neutral Galactic absorption; \texttt{po} for the AGN power-law continuum, whose spectral index is fixed to the value measured from the \axaf/HETG observation of \ngc\ by \citetalias{reynolds_2020}; and \texttt{bvvapec} for the broadened, ionized emission from the ICM.~In the latter,~the line broadening accounts for the Doppler motions of the emitting gas.~We set the elemental abundances and temperature from \hitomi\ observations of Perseus \citep[][]{atomicdata_hitomi_2018}.~With the $\sim9^{''}$~angular resolution of \newathena, the contribution of the surrounding ICM must be explicitly included in the spectral modeling.~Importantly, the high S/N anticipated for \newathena/X-IFU observations should enable the AGN and ICM spectral components to be disentangled via their distinct spectral signatures.~The recent \xrism\ observations of Perseus cannot be used to refine our baseline model as its inferred \texttt{bvvapec}~parameters are dominated by a region where the X-ray emission from \ngc\ contributes substantially to the observed X-ray flux.

Fitting the simulated spectrum with the fiducial astrophysical model, allowing the photon index, power-law normalization, and \texttt{bvvapec} normalization to vary, yields a reduced Cash statistic of $C/\mathrm{dof}= 15\,422 / 15\,076 = 1.02$.~Although the spectrum in Figure \ref{fig:astrophysical_model} has been binned for illustrative purposes,~our posteriors on ALPs are inferred by performing spectral fitting on the unbinned simulated data.~Figure \ref{fig:astrophysical_model} shows the corresponding data-to-model residuals are shown in the lower panel of Figure \ref{fig:astrophysical_model}.~These residuals illustrate the level of statistical fluctuations against which energy-dependent photon--ALP signatures must be distinguished.~In particular,~photon--ALP conversion for sufficiently low $g_\mathrm{a\gamma}$~values produces spectral modulations whose amplitudes are negligible compared with the statistical fluctuations in the simulated data, yielding goodness-of-fit statistics effectively indistinguishable from those of the fiducial model.

\subsection{Four prescriptions for the ICM magnetic field.}
\label{subsection:subsec4.3}
\noindent We consider four prescriptions for the ICM magnetic field.~Two of these correspond to the cell-based \textit{Models A} and \textit{B} for the Perseus cluster of \citetalias{reynolds_2020},~while the other two are inferred from the MHD simulation of \citetalias{dominguez-fernandez_2024} at two different runtimes. 

\textit{Model A} of \citetalias{reynolds_2020}~assumes a radial scaling of the field strength with the ICM electron density, following a widely-used $\beta$-profile parameterization, $B(r)=B_0[n_e(r)/n_0]^\eta$, where $B_0$ and $n_0$ denote the central magnetic field strength and electron density, respectively, and $\eta$ controls the radial decline of the $B$-field strength.~The value of $B_0 = 25 \ \mu\mathrm{G}$ is adopted, taken from \citet{taylor_2006} (see also Fig.~\ref{fig:projected_maps}).

\textit{Model B} of \citetalias{reynolds_2020}~adopts a somewhat more conservative prescription, restricting the normalization of the $B$-field strength 
to that at 25 kpc, $B_0(25 \ \mathrm{kpc})=7.5 \mu\mathrm{G}$,~while imposing a constant ratio of thermal to magnetic pressure of $\beta_\mathrm{pl}=P_\mathrm{th}/P_B=100$.

Both \textit{Models A}~and \textit{B}~approximate the turbulent magnetic field as a succession of domains with randomly oriented field directions, subject to their respective assumptions about magnetic field coherence lengths.

The remaining two prescriptions are informed by the MHD simulation, as already described in Sec.~\ref{sec:sec3}.

For each of two cell-based prescriptions, we consider \numberofrays\ independent $B$-field realizations to account for the unknown field along the line-of-sight.~As described in Section \ref{subsection:4.1},~for each $g_\mathrm{a\gamma}$~value in the two MHD models,~216 distinct rays are considered instead.

The $B$-field strengths and some representative photon--ALP conversion probabilities for each of the four prescriptions are illustrated in Figs. \ref{fig:b_field_projections} and \ref{fig:survivals}, and discussed in Sec.~\ref{sec:sec6}.

\section{Results}
\label{sec:sec5}

\begin{figure*}[htbp!]
        \centering
        \includegraphics[width=.805\textwidth,height=.305025\textwidth]{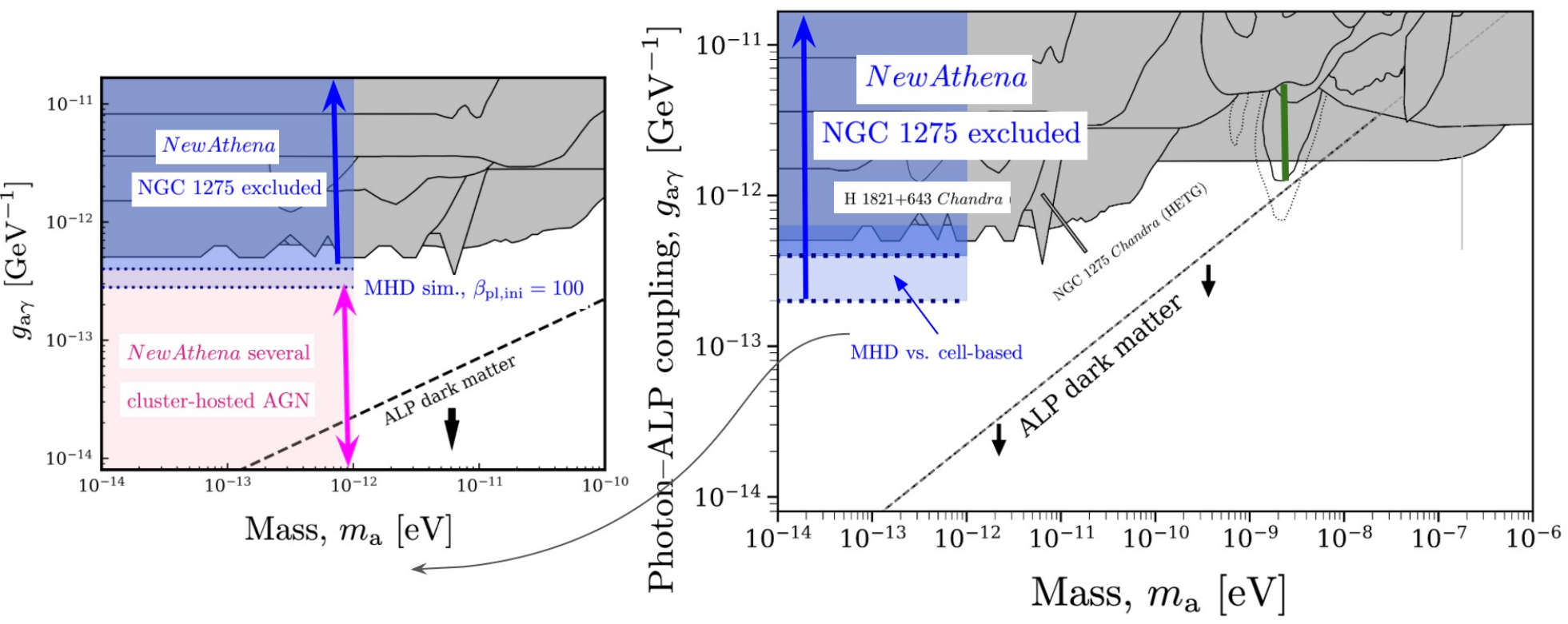}
        \caption{\textit{Main panel (right)}: Excluded parameter space (gray) and projected bounds on very-light ALP projections from \newathena/X-IFU (blue) for the ALP--photon coupling \gag\ as a function of ALP mass \ma.~The gray shaded regions mark existing astrophysical bounds and limits from axion DM searches in laboratory setups (i.e.~haloscopes).~The dashed line labeled~`ALP dark matter'~shows the allowed parameter space if ALPs constitute the entirety of the DM in the Universe if produced via the misalignment mechanism.~Dotted colored lines mark our projected bounds for \newathena\ based on a single $200 \ \mathrm{ks}$ observation of \ngc\ at 99.7\% confidence, comparing the MHD models (inferred with both the pre- and post-merger simulation)~and the more favorable cell-based model (\textit{1275a}); see also Tab.~\ref{tab:axionlimits} and discussions in Sec.~\ref{sec:sec6}).~These projected bounds exceed the current best bounds on very-light ALPs set by \axaf/Grating observations of the cluster-hosted AGN H~1821+643 \citepalias{sisk-reynes_2023}.~The solid contours around masses $\approx$$1 \ \mathrm{neV}$ display the $\approx$ $2\sigma$ upper bounds on such ALPs presented in \citet{malyshev_2025_nature} using \fermi\ observations of 30 AGN, along with their projected constraints accounting for statistical uncertainties (dotted black lines).~The latter are $\approx$$40\times$ more sensitive than those inferred via a \fermi\ observation of \ngc~(where this improvement is indicated by the green, vertical line).~\textit{Inset (left)}:~The pink region highlights the extended parameter space that \newathena\ could probe when combining posterior distributions inferred across a sample of cluster-hosted AGN systems, reaching lower upper bounds of \gag\ from the nondetection of ALP-induced signatures while directly accessing the ALP DM region,~where we adopt the same scaling as \citet{malyshev_2025_nature}.~The dashed dotted blue lines show our \newathena/X-IFU projections for both MHD models employed throughout this work,~as well as the expected bounds if the MHD simulation of \citetalias{dominguez-fernandez_2024} been initialized with a thermal-to-magnetic pressure ratio value of $\beta_\mathrm{pl, ini} = 100$ instead of  $\beta_\mathrm{pl, ini} = 200$ (see discussions in Section \ref{subsection:6.2}).~Not shown are several bounds on ALP parameter space from the literature,~including astrophysical bounds from axion stars \citep{escudero_2024_axionstars}~and from \nustar\ observations of M82 and M87 \citep{ning_2025_m82}.~Generated with the \textsc{AxionLimits} tool \citep{AxionLimits}.}
        \label{fig:exclusion} 
    \end{figure*}

\noindent Figure \ref{fig:exclusion} presents the projected $3\sigma$ exclusion limits on very-light ALPs (masses \ma~$\leq 10^{-12} \ \mathrm{eV}$)~from a 200 ks \newathena/X-IFU observation of \ngc\ from a nondetection of ALP-induced spectral distortions for the four ICM field prescriptions we have considered.~The corresponding $3\sigma$~sigma upper limits on the photon–ALP coupling are summarized in Table \ref{tab:axionlimits}.

\begin{table}[h!]
\centering
\caption{Upper limits on \gag\ at the 99.7\% level inferred for the four ICM $B$-field prescriptions considered in this work: the two novel MHD models,~and the two cell-based literature models for Perseus employed in \citetalias{reynolds_2020} (as described in Secs.~\ref{sec:sec3} and~\ref{subsection:subsec4.3},~respectively).~The current best limits from \axaf/Grating observations of the cluster-hosted AGN H 1821+643 exclude all photon--ALP couplings $g_\mathrm{a\gamma} > 6.3 \times 10^{-13} \ {\mathrm{GeV}}^{-1}$ for $m_\mathrm{a} < 10^{-12} \ \mathrm{eV}$ \citepalias{sisk-reynes_2023} at the 3$\sigma$ level.}
\label{tab:axionlimits}
\vspace*{.3cm}
\begin{tabular}{lc}
\hline
\textbf{$B$-field model} & \textbf{Upper limit on \gag~[GeV$^{-1}$]} \\
\hline  \vspace*{-0.25cm} \\ 
MHD pre-merger & $4.0 \times 10^{-13}$ \\[2pt]
MHD post-merger, $6 \ \mathrm{Gyr}$ & $4.0 \times 10^{-13}$ \\[2pt]
Literature,~\textit{1275a} & $2.0 \times 10^{-13}$ \\[2pt]
Literature,~\textit{1275b} & $2.5 \times 10^{-13}$ \\
\hline
\end{tabular}
\end{table}

To compare with existing constraints,~Figure \ref{fig:exclusion} includes the exclusion limit derived by \citetalias{reynolds_2020} from a 490 ks \axaf/HETG observation of NGC 1275 while adopting the cell-based model \textit{1275b} (which is more conservative than the \textit{1275a} cell-based model;~e.g.~see Fig.~\ref{fig:b_field_projections}~and Sec.~\ref{subsection:subsec4.3}).~The \textit{1275b}~analysis of \citetalias{reynolds_2020} excluded photon--ALP couplings $g_\mathrm{a\gamma}>8\times 10^{-13} \ \mathrm{GeV}^{-1}$ for all light ALPs (\ma~$<10^{-12} \ \mathrm{eV}$).~More recently,~\citetalias{sisk-reynes_2022}~obtained the current most sensitive X-ray spectroscopic bounds on very-light ALPs, excluding couplings $>6.3\times 10^{-13} \ \mathrm{GeV}^{-1}$ at the 99.7\% level using combined \axaf/LETG and \axaf/HETG observations of \sourceshortname.~This AGN is $\approx$$10\times $~brighter in X-rays than \ngc\ (if \ngc\ is not flaring)~and resides in a more massive galaxy cluster than Perseus, also making it another compelling target for future ALP searches with \newathena.

\section{Discussion}
\label{sec:sec6}
\subsection{Comparison with existing projections from \athena.}

\label{subsection:6.1}

\noindent Table \ref{tab:axionlimits} indicates that even a moderate 200 ks \newathena\ exposure would provide competitive and stronger constraints on very-light ALPs than obtained from \axaf/Gratings at the present time.~The two literature cell-based models yield the strongest projected limits, excluding all photon--ALP coupling strengths \gag~$>2.0\times 10^{-13} \ \mathrm{GeV}^{-1}$ and $>2.5\times 10^{-13} \ \mathrm{GeV}^{-1}$~at the 99.7\% level, respectively.~The MHD-informed prescriptions lead to slightly less stringent bounds of \gag~$>4.0\times 10^{-13} \ \mathrm{GeV}^{-1}$.~Although the two MHD snapshots exhibit substantially different field strengths -- especially since the $t = 6 \ \mathrm{Gyr}$ snapshot has central field strengths $\sim$5 times lower than the pre-merger one --, the large-scale filamentary structure shown in Figure \ref{fig:projected_maps}~is likely responsible for the enhanced ALP sensitivity in this snapshot.~Therefore,~this large-scale feature could play a more important role in shaping the inferred posterior constraints than the overall $B$-field  normalization alone.~We discuss this further in Sec.~\ref{subsection:6.2}.

The reduced sensitivity of \newathena's projected bound on ALPs relative to the optimal bounds from \athena~is an expected consequence of the mission's revised effective area.~At 1 keV, the collecting area has gone from 1.4 $\mathrm{m}^2$~to~1.1 $\mathrm{m}^2$, reducing the number of source photons available to identify the spectral modulations associated with photon–ALP conversion (note that a reduction in effective area applies through the whole \newathena\ bandpass).~In particular, \citetalias{sisk-reynes_2023} found that the nondetection of ALP–induced spectral distortions in a 200 ks simulated \athena\ observation to \ngc\ would exclude all photon–ALP coupling strengths~$g_\mathrm{a\gamma} > 6.3\times 10^{-14} \ {\rm GeV}^{-1}$ for very-light ALPs at the 99.7\% level if not accounting for the possible effects of systematic uncertainties (see their Section 5).~While the reduced collecting area is the dominant instrumental driver of the difference in the projected bounds on very-light ALPs from \athena~vs.~\newathena,~in general,~the actual sensitivity to ALPs does depend on the energy-dependent instrumental response, source spectrum, background.

Through this work,~we have \textit{not}~explicitly quantified the impact of instrumental~(or systematic)~uncertainties on the projected constraints.~Following \citetalias{sisk-reynes_2023}, a weakening of~$\approx$0.4~dex may instead be considered to all the reported upper limits on \gag~reported here when accounting for these systematics.~In future,~considering them will be essential because they may otherwise mimic energy-dependent residuals in the observed spectra.~However,~we stress that more sophisticated machine learning techniques than those employed by~\citetalias{sisk-reynes_2023}~may offer a promising avenue to mitigate the impact of these systematics.
    
\subsection{Dependence of the projected bounds on the magnetic field model.}

\noindent The choice of ICM model introduces a source of uncertainty in the projected ALP sensitivity.~The $3\sigma$ upper limits on \gag~(Table \ref{tab:axionlimits}) span $\approx$0.3 dex, where the MHD-informed prescriptions yield slightly weaker constraints than the cell-based models in the literature, with \textit{1275a} yielding more favorable constraints than \textit{1275b} by 0.1 dex. This difference is unsurprising, as the \textit{1275b} cell-based model is more conservative than \textit{1275a}, as illustrated by the lower central magnetic field strengths predicted by model \textit{1275b} compared to \textit{1275a} \citepalias[Fig.~\ref{fig:b_field_projections};~see also Sec.~3 of][]{reynolds_2020}.

The difference in the ALP bounds between the MHD and cell-based models is unsurprising as the MHD simulation of \citetalias{dominguez-fernandez_2024} we have employed was initialized with a thermal-to-magnetic pressure ratio of $\beta_\mathrm{pl, ini} = 200$ (Section \ref{sec:sec3}),~whereas the two cell-based models of \citetalias{reynolds_2020} are constructed to broadly reproduce a value of $\beta_\mathrm{pl} = 100$ across the Perseus cluster (i.e.~up to 1.5 Mpc; Section \ref{subsection:subsec4.3}).~The inset of Figure \ref{fig:exclusion} shows the expected MHD-inferred projections on very-light ALPs from a 200 ks \newathena/X-IFU observation of NGC 1275, as if the simulation of \citetalias{dominguez-fernandez_2024} had instead been initialized with a thermal-to-magnetic pressure ratio of $\beta_\mathrm{pl, ini} = 100$. These new projections, computed following Section 5.2.1 of \citetalias{sisk-reynes_2022}, would exclude all photon--ALP couplings $g_\mathrm{a\gamma} > 2.8\times {10}^{-13} \ {\mathrm{GeV}}^{-1}$ for $m_\mathrm{a}<10^{-12} \ \mathrm{eV}$.

While the magnetic field strength radial profiles extracted from the MHD simulations have broadly similar shapes and differ only in normalization (with the later snapshot exhibiting a field strength $\approx$5 times weaker;~Fig.~\ref{fig:b_field_projections}), their field configurations differ because they capture different dynamical stages of the merger.~In the lower panel of Fig.~\ref{fig:projected_maps} we see that the later snapshot ($\sim$6 Gyr) presents a large-scale (i.e.~a few $\times 100$ kpc across) filamentary structure that arises as the secondary core returns and crosses the primary cluster's center a second time.~These bulk motions imprint coherent, non-Gaussian structure on the magnetic field.~Therefore, the fact that the two different snapshots yield identical projected bounds (i.e.~projections)~on very-light ALPs suggests that this large-scale filament may enhance the photon–ALP mixing probability, consistent with the MHD study of \citet{carenza_2023}.

Nevertheless, the perpendicular $B$-field components sampled along the rays have, on average, intensities approximately 10 times lower than the volume-averaged field strengths in both snapshots (illustrated in Figs.~\ref{fig:b_field_projections} and~\ref{fig:projected_maps},~respectively). This suggests that the \numberofrays\ rays we have considered per \gag\ value may not adequately sample the three-dimensional structure of the magnetic field across the cluster volume in either the pre-merger or post-merger snapshots.~Consequently, our projected ALP constraints may be conservative, and could potentially be more stringent if a larger number of rays per \gag\ value were considered. This will be investigated in \citet{hiscocks+inprep}.


\label{subsection:6.2}

\subsection{Photon--ALP conversion in MHD.}

\noindent \cite{carenza_2023}~found that MHD-informed B-field structures can enhance photon–ALP conversion relative to simplified stochastic prescriptions.~Our results \textit{do not reproduce} this enhancement (Figure \ref{fig:survivals};~Table \ref{tab:axionlimits}), but neither do they necessarily contradict it:~the B-field models considered here differ in their normalization and physical properties, preventing a direct comparison.~Establishing whether realistic MHD structures systematically enhance or suppress photon--ALP conversion requires controlled comparisons between $B$-field prescriptions with similar strengths and statistical properties, which we will elaborate on in~\citet{hiscocks+inprep}.

Beyond their impact on the overall sensitivity to a given value of the photon--ALP coupling \gag, the MHD-informed prescriptions of the ICM we have adopted produce qualitatively different photon survival probabilities than the two cell-based models considered here.~Figure \ref{fig:survivals}~shows that the MHD-informed prescriptions generally produce smoother photon survival probabilities.~These are characterized by fewer rapid, irregular -- albeit more significant in amplitude -- oscillations in energy space and reduced cell-to-cell scatter compared with the literature cell-based models.~This behavior may reflect the spatially correlated structures naturally captured by the MHD simulations.~This contrasts with the independently assigned magnetic field orientations in successive cells of the cell-based models.

Differences in the adopted coherence length distributions may also contribute to the more rapid spectral oscillations predicted by the \textit{1275a}~and~\textit{1275b}~cell-based models.~Interestingly, the MHD realizations exhibit, on average,~localized decrements in the photon survival probability, corresponding to enhanced photon--ALP conversion over specific energy intervals (Figure \ref{fig:survivals}).~These features suggest that conversion is not only sensitive to the overall $B_\perp$, but also to its detailed spatial structure and coherence along the line-of-sight.~In particular, large-scale $B$-field correlations, and potentially non-Gaussian structures associated with the dynamical evolution of the ICM, may imprint distinctive features on photon--ALP conversion spectra that are not fully captured by conventional stochastic cell-based prescriptions.

A more comprehensive investigation of these effects will be explored in \citet{hiscocks+inprep}.~Such comparisons will be essential for disentangling the effects of magnetic field strength from those of its spatial structure and for establishing the robustness of ALP constraints inferred from realistic cluster magnetic fields.~For further comparison with the results presented in \citet{carenza_2023},~photon--ALP propagation in the `massive ALP regime'~(where $m_\mathrm{a} >> \omega_\mathrm{pl}$) through MHD-informed fields is also underway~\citep{hiscocks+inprep}.

\subsection{Implications for ALP phenomenology.}
\label{subsec:6.4}
\noindent Despite the differences between the four distinct magnetic field prescriptions considered here -- that is, the two MHD models and two cell-based models --, all four reach projected sensitivities on the ALP parameter space stronger than the most stringent existing X-ray spectroscopic constraints on very-light ALPs to date by $0.2 - 0.4 \ \mathrm{dex}$ (Figure \ref{fig:exclusion}).~This is particularly encouraging given the relatively moderate 200 ks exposure considered here.

The \gag\ bounds we have inferred here do not require ALPs to constitute any fraction of the DM abundance.~Consequently, the resulting constraints apply to a broad class of theories beyond the Standard Model, including scenarios in which ALPs act as mediators between visible and dark sectors or arise as additional degrees of freedom with light masses.~Such searches are also increasingly relevant in the context of string axiverse scenarios, which predict the possible existence of multiple light axion-like states spanning a broad range of masses and couplings \citep{arvanitaki_axiverse_2010}.

Looking beyond individual targets, the inset in Figure \ref{fig:exclusion}~illustrates the potential sensitivity attainable from future \newathena\ observations of several bright cluster-hosted AGN from the MHD prediction, assuming an initial thermal-to-magnetic pressure ratio of $\beta_\mathrm{pl,ini} = 100$. These projections are based on approximate sensitivity re-scalings motivated by \cite{malyshev_2025_nature} shown in Figure \ref{fig:exclusion} and should therefore be interpreted as indicative rather than rigorous forecasts.

Given the growing sample of cluster-hosted AGN already investigated in X-ray searches for ALPs, a coordinated observational program targeting $\approx$ 5–20 NGC 1275-like bright AGNs centered in clusters (including those used in previous ALP searches, as listed in Section \ref{subsection:subsec1.1})~offers a promising route toward substantially improved constraints.

As demonstrated by \citet{malyshev_2025_nature}, who considered a sample of  AGN hosted by or located behind clusters – all observed by the \fermi\ Gamma-Ray Telescope –, combining independent sightlines would also help mitigate the dependence of the inferred sensitivity on the particular magnetic field orientation along any individual line-of-sight, although uncertainties in the underlying cluster field prescriptions would remain.

Under favorable assumptions, such a program could achieve sensitivities approaching the parameter space~(i.e.~\gag\ values)~associated with ALP dark matter produced through the misalignment mechanism at $m_\mathrm{a} \approx 10^{-13} - 10^{-12} \ \mathrm{eV}$~(shown by the diagonal, dash-dotted line in Fig.~\ref{fig:exclusion}).~Importantly, this comparison does not imply that our spectroscopic constraints assume ALPs constitute DM.~Reaching the theoretical ALP DM region through an independent astrophysical observable would provide a valuable test of light pseudoscalar physics and strengthen \newathena's role in searches physics beyond the Standard Model.

While a similar methodology could be adopted to expand the parameter space probed by ALP searches with \axaf, we caution that its progressive loss of soft band sensitivity could significantly compromise its ability to constrain the ALP parameter space. The current tightest constraints on ALPs rely on a total exposure of 570 ks on H~1821+643, approximately 82\% of which was obtained through archival LETG observations with \axaf's ACIS detector taken in the early 2000s, over an observed energy band of 0.8--8.5 keV~\citepalias{sisk-reynes_2022}. However, owing to the progressive build-up of contamination on ACIS, \axaf\ has effectively lost sensitivity to photons below approximately 1.5 keV. This degradation is particularly concerning for future ALP searches and provides further motivation for the upcoming \newathena\ observations.

\section{Summary}
\label{sec:sec7}
\begin{itemize}
    \item We have presented the first projected constraints on very-light ALPs from \newathena/X-IFU observations of the central AGN in the Perseus cluster from the nondetection of ALP-induced spectral distortions as X-ray photons traverse the cluster magnetic field.~This is also the first work exploring the possible effects of MHD vs.~cell-based $B$-field models on these \newathena/X-IFU inferred constraints on ALP parameter space.~We have adopted two realistic models of the ICM using two snapshots of an idealized MHD simulation of a galaxy cluster merger.~The two distinct snapshots allow us to test the sensitivity of ALPs to two different dynamical stages of the cluster.~We have also adopted two simplified, one-dimensional cell-based models for Perseus which have previously been employed in the literature. 

\item The large collecting area and unprecedented spectral resolution of the X-IFU allow \newathena\ to reach unmatched sensitivity to photon--ALP interactions, exceeding the current most sensitive constraints using $>500$ ks of \axaf/Grating observations of the extraordinarily luminous quasar H~1821+643 \citepalias{sisk-reynes_2022}.~We find that a 200 ks \newathena/X-IFU observation of \ngc\ will exclude all photon–ALP coupling values $g_\mathrm{a\gamma} > (2-4) \times 10^{-13} \ {\mathrm{GeV}}^{-1}$ for all masses $m_\mathrm{a} < 10^{-12} \ \mathrm{eV}$ (depending on the magnetic field model) at the 99.7\% level.~These projected bounds define a region of parameter space that may otherwise be inaccessible with X-ray spectroscopy of individual cluster-hosted AGN with current X-ray observatories.~A comprehensive overview of the possible effects of systematic uncertainties was recently conducted in \citetalias{sisk-reynes_2023} for \athena, who showed that a relatively simple machine learning algorithm can at partially mitigate the effects of systematic uncertainties. 

\item We believe this is the first study to exploit a realistic magnetic field model of the ICM from an MHD simulation of a galaxy cluster in the context of ALPs. Our MHD-inferred projected constraints on ALPs are marginally weaker than the cell-based projected constraints obtained in this work. The 99.7\% credible upper bounds on \gag\ inferred from the two MHD models are comparable, despite the weaker central $B$-field strength in the post-merger snapshot (at 6 Gyr).~Since a large-scale filament has developed by this later epoch as a result of the bulk motions induced by the merger (Figure \ref{fig:projected_maps}), this finding may indicate that non-Gaussian features in the ICM magnetic field can enhance the photon--ALP conversion probability in ways that are not captured by conventional magnetic-field models.~It therefore highlights the potentially important role of both the $B$-field strength and spatial structure in determining photon--ALP mixing \citep[see also][]{carenza_2023}.~While a detailed comparison between their work and our MHD models will be presented in \cite{hiscocks+inprep}, our results suggest that adopting MHD-based ICM field models is a promising avenue for forthcoming ALP studies.

\item While our projected constraints apply regardless of whether ALPs constitute an appreciable fraction of the cosmological DM abundance,~their implications extend to ALP DM searches.~Observations of a population of sufficiently bright cluster-hosted AGN whose $B$-field strengths and distribution of coherence lengths are broadly known hold exciting prospects for being sensitive to the parameter space of ALP DM at masses $m_\mathrm{a} \approx 10^{-13} - 10^{-12} \ \mathrm{eV}$. Such projected bounds (show by the pink region in Fig.~\ref{fig:exclusion}) have been inspired from similar studies on a population of AGN observed by \fermi\ presented in \citet{malyshev_2025_nature}. 

\item We have focused on searches for ALP–induced spectral modulations in the X-ray emission of cluster-hosted AGN. Although an exciting frontier for \newathena, we have not investigated complementary searches for ALP–induced spectral distortions in the emission spectrum of the ICM itself \citep{conlon_thermal-spectra_2016}. Another promising avenue is to assess the detectability of injected ALP spectral signatures with \newathena/X-IFU spectra.~While beyond the scope of this work, the latter was explored for \athena\ by \citetalias{sisk-reynes_2023}.

\end{itemize}

 \bigskip

\noindent {\bf Acknowledgements:}
JSR thanks Francisco Carrera Troyano and James H. Matthews for useful feedback on our manuscript, and Anna Ogorzalek and François Mernier for their guidance on interpreting recent \xrism\ observations of the Perseus cluster.~JSR thanks Denys Malyshev for insightful discussions on the results presented in \citet{malyshev_2025_nature}~and for providing a digitized version of their results which are shown in Figure \ref{fig:exclusion}.~JSR and HH thank M.~C.~David Marsh for useful discussions on \citet{carenza_2023}.~JSR thanks Dominique Eckert and Maite Ceballos for advice on the \newathena\ Special Issue.

A significant portion of the code developed for this work was written by HH from September 2025 -- May 2026 while undertaking the Smithsonian Astrophysical Observatory / University of Southampton Astronomy Master's Program, supported by the Smithsonian Institution Scholar Award 488100HH00255, under the supervision of JSR, PDF, and JH.~JSR acknowledges support from NASA ADAP Program Grant 80NSSC24K0617.~PDF acknowledges the support provided by PAPIIT-DGAPA-UNAM through Projects No.~IN108526, IA105227.~Support for JAZ was provided by the \axaf\ X-ray
Observatory Center, which is operated by the Smithsonian Astrophysical Observatory for and on behalf of NASA under
contract NAS8-03060.~TTQN is supported by the Swedish Research Council under contract 2022-04283.~A.P.~acknowledges financial support from ANID/FONDECYT/Postdoctorado No.~3260848 and NASA grants 80NSSC26K0159 and 80NSSC26K090.~\textit{Software and databases}: \pyxspec,~\xspec,~\alpro,~\python~(\pandas, \numpy, \matplotlib)~and~\textsc{AxionLimits}~\citep{AxionLimits}. 

\bigskip 
\noindent \textbf{AI statement:}~Generative AI (ChatGPT) was used for language editing and proofreading, code debugging, and assistance with script parallelization.~These coding contributions did not alter the underlying functionality of the scripts used throughout this work.~All authors take full responsibility for the results and discussions presented in this paper.

\bigskip 

\noindent
\noindent \textbf{Author contributions (CREdit):}~JSR: Conceptualization, Formal analysis, Investigation, Methodology, Project administration, Supervision, Visualization, Writing – original draft, Writing – review and editing.~HH: Conceptualization, Data curation, Formal analysis, Investigation, Methodology, Software, Visualization, Writing – review and editing.~PDF: Data curation, Resources, Supervision, Validation, Visualization, Writing – review and editing (Section \ref{sec:sec3} and \ref{subsection:6.2}).~JH: Resources, Supervision, Validation, Writing – review and editing (Section \ref{sec:sec3}).~TTQN: Writing – review and editing (Section \ref{subsec:6.4}).~RMK: Methodology (Section \ref{subsection:3.1}), Writing – review and editing.~TW:~Methodology (possible targets for future follow-up searches), Writing – review and editing.~CSR, AP,~FP: Writing – review and editing.

\bibliographystyle{elsarticle-harv} 
\bibliography{refs} 

@STRING{mnras = "Monthly Notices of the Royal Astronomical Society"}

@STRING{jcap = "Journal of Cosmology and Astroparticle Physics"}

@ARTICLE{cruise_2025_newathena,
       author = {{Cruise}, Mike and {Guainazzi}, Matteo and {Aird}, James and {Carrera}, Francisco J. and {Costantini}, Elisa and {Corrales}, Lia and {Dauser}, Thomas and {Eckert}, Dominique and {Gastaldello}, Fabio and {Matsumoto}, Hironori and et al.},
        title = "{The NewAthena mission concept in the context of the next decade of X-ray astronomy}",
      journal = {Nature Astronomy},
         year = 2025,
        month = jan,
       volume = {9},
        pages = {36-44},
          doi = {10.1038/s41550-024-02416-3},
archivePrefix = {arXiv},
       eprint = {2501.03100},
 primaryClass = {astro-ph.IM},
       adsurl = {https://scixplorer.org/abs/2025NatAs...9...36C}
}

@ARTICLE{ning_2025_m82,
       author = {{Ning}, Orion and {Safdi}, Benjamin R.},
        title = "{Leading Axion-Photon Sensitivity with NuSTAR Observations of M82 and M87}",
      journal = {\prl},
         year = 2025,
        month = may,
       volume = {134},
       number = {17},
          eid = {171003},
        pages = {171003},
          doi = {10.1103/PhysRevLett.134.171003},
archivePrefix = {arXiv},
       eprint = {2404.14476},
 primaryClass = {hep-ph},
       adsurl = {https://scixplorer.org/abs/2025PhRvL.134q1003N}
}

@ARTICLE{escudero_2024_axionstars,
       author = {{Escudero}, Miguel and {Pooni}, Charis Kaur and {Fairbairn}, Malcolm and {Blas}, Diego and {Du}, Xiaolong and {Marsh}, David J.~E.},
        title = "{Axion star explosions: A new source for axion indirect detection}",
      journal = {\prd},
         year = 2024,
        month = feb,
       volume = {109},
       number = {4},
          eid = {043018},
        pages = {043018},
          doi = {10.1103/PhysRevD.109.043018},
archivePrefix = {arXiv},
       eprint = {2302.10206},
 primaryClass = {hep-ph},
       adsurl = {https://scixplorer.org/abs/2024PhRvD.109d3018E}
}

@ARTICLE{zuhone_2011,
       author = {{ZuHone}, J.~A.},
        title = "{A Parameter Space Exploration of Galaxy Cluster Mergers. I. Gas Mixing and the Generation of Cluster Entropy}",
      journal = {\apj},
         year = 2011,
        month = feb,
       volume = {728},
       number = {1},
          eid = {54},
        pages = {54},
          doi = {10.1088/0004-637X/728/1/54},
archivePrefix = {arXiv},
       eprint = {1004.3820},
 primaryClass = {astro-ph.CO},
       adsurl = {https://ui.adsabs.harvard.edu/abs/2011ApJ...728...54Z}
}

@ARTICLE{brzycki+zuhone_2019,
       author = {{Brzycki}, Bryan and {ZuHone}, John},
        title = "{A Parameter Space Exploration of Galaxy Cluster Mergers. II. Effects of Magnetic Fields}",
      journal = {\apj},
         year = 2019,
        month = oct,
       volume = {883},
       number = {2},
          eid = {118},
        pages = {118},
          doi = {10.3847/1538-4357/ab3983},
archivePrefix = {arXiv},
       eprint = {1904.10024},
 primaryClass = {astro-ph.CO},
       adsurl = {https://ui.adsabs.harvard.edu/abs/2019ApJ...883..118B}
}

@ARTICLE{2024ApJ...974..234B,
       author = {{Bellomi}, Elena and {ZuHone}, John A. and {Weinberger}, Rainer and {Walker}, Stephen A. and {Zhuravleva}, Irina and {Ruszkowski}, Mateusz and {Markevitch}, Maxim},
        title = "{On the Origin of the Ancient, Large-scale Cold Front in the Perseus Cluster of Galaxies}",
      journal = {\apj},
         year = 2024,
        month = oct,
       volume = {974},
       number = {2},
          eid = {234},
        pages = {234},
          doi = {10.3847/1538-4357/ad6e83},
archivePrefix = {arXiv},
       eprint = {2310.09422},
 primaryClass = {astro-ph.HE},
       adsurl = {https://ui.adsabs.harvard.edu/abs/2024ApJ...974..234B}
}

@ARTICLE{2018MNRAS.476.2086L,
       author = {{Lilley}, Edward J. and {Evans}, N. Wyn and {Sanders}, Jason L.},
        title = "{The super-NFW model: an analytic dynamical model for cold dark matter haloes and elliptical galaxies}",
      journal = {\mnras},
         year = 2018,
        month = may,
       volume = {476},
       number = {2},
        pages = {2086-2091},
          doi = {10.1093/mnras/sty295},
archivePrefix = {arXiv},
       eprint = {1802.03349},
 primaryClass = {astro-ph.GA},
       adsurl = {https://ui.adsabs.harvard.edu/abs/2018MNRAS.476.2086L}
}

@article{1976A&A....49..137C,
  title={X-rays from hot plasma in clusters of galaxies},
  author={Alfonso Cavaliere and Roberto Fusco-Femiano},
  journal={Astronomy and Astrophysics},
  year={1976},
  volume={49},
  pages={137-144},
  url={https://api.semanticscholar.org/CorpusID:118589894}
}

@ARTICLE{2013MNRAS.435.3111Z,
       author = {{Zhuravleva}, I. and {Churazov}, E. and {Sunyaev}, R. and {Sazonov}, S. and {Allen}, S.~W. and {Werner}, N. and {Simionescu}, A. and {Konami}, S. and {Ohashi}, T.},
        title = "{Resonant scattering in the Perseus Cluster: spectral model for constraining gas motions with Astro-H}",
      journal = {\mnras},
         year = 2013,
        month = nov,
       volume = {435},
       number = {4},
        pages = {3111-3121},
          doi = {10.1093/mnras/stt1506},
archivePrefix = {arXiv},
       eprint = {1308.1956},
 primaryClass = {astro-ph.HE},
       adsurl = {https://ui.adsabs.harvard.edu/abs/2013MNRAS.435.3111Z}
}

@article{atomicdata_hitomi_2018,
	doi = {10.1093/pasj/psx156},
  
	url = {https://doi.org/10.1093\%2Fpasj\%2Fpsx156},
  
	year = 2018,
	month = {mar},
  
	publisher = {Oxford University Press ({OUP})},
  
	volume = {70},
  
	number = {2},
  
	author = {Hitomi Collaboration, Felix Aharonian and Hiroki Akamatsu and Fumie Akimoto and Steven W Allen and Lorella Angelini and Marc Audard and Hisamitsu Awaki and Magnus Axelsson and Aya Bamba and Marshall W Bautz and Roger Blandford and Laura W Brenneman and Gregory V Brown and Esra Bulbul and Edward M Cackett and Maria Chernyakova and Meng P Chiao and Paolo S Coppi and Elisa Costantini and Jelle de Plaa and Cor P de Vries and Jan-Willem den Herder and Chris Done and Tadayasu Dotani and Ken Ebisawa and Megan E Eckart and Teruaki Enoto and Yuichiro Ezoe and Andrew C Fabian and Carlo Ferrigno and Adam R Foster and Ryuichi Fujimoto and Yasushi Fukazawa and Akihiro Furuzawa and Massimiliano Galeazzi and Luigi C Gallo and Poshak Gandhi and Margherita Giustini and Andrea Goldwurm and Liyi Gu and Matteo Guainazzi and Yoshito Haba and Kouichi Hagino and Kenji Hamaguchi and Ilana M Harrus and Isamu Hatsukade and Katsuhiro Hayashi and Takayuki Hayashi and Kiyoshi Hayashida and Natalie Hell and Junko S Hiraga and Ann Hornschemeier and Akio Hoshino and John P Hughes and Yuto Ichinohe and Ryo Iizuka and Hajime Inoue and Yoshiyuki Inoue and Manabu Ishida and Kumi Ishikawa and Yoshitaka Ishisaki and Masachika Iwai and Jelle Kaastra and Tim Kallman and Tsuneyoshi Kamae and Jun Kataoka and Satoru Katsuda and Nobuyuki Kawai and Richard L Kelley and Caroline A Kilbourne and Takao Kitaguchi and Shunji Kitamoto and Tetsu Kitayama and Takayoshi Kohmura and Motohide Kokubun and Katsuji Koyama and Shu Koyama and Peter Kretschmar and Hans A Krimm and Aya Kubota and Hideyo Kunieda and Philippe Laurent and Shiu-Hang Lee and Maurice A Leutenegger and Olivier Limousin and Michael Loewenstein and Knox S Long and David Lumb and Greg Madejski and Yoshitomo Maeda and Daniel Maier and Kazuo Makishima and Maxim Markevitch and Hironori Matsumoto and Kyoko Matsushita and Dan McCammon and Brian R McNamara and Missagh Mehdipour and Eric D Miller and Jon M Miller and Shin Mineshige and Kazuhisa Mitsuda and Ikuyuki Mitsuishi and Takuya Miyazawa and Tsunefumi Mizuno and Hideyuki Mori and Koji Mori and Koji Mukai and Hiroshi Murakami and Richard F Mushotzky and Takao Nakagawa and Hiroshi Nakajima and Takeshi Nakamori and Shinya Nakashima and Kazuhiro Nakazawa and Kumiko K Nobukawa and Masayoshi Nobukawa and Hirofumi Noda and Hirokazu Odaka and Takaya Ohashi and Masanori Ohno and Takashi Okajima and Naomi Ota and Masanobu Ozaki and Frits Paerels and St{\'{e}
}phane Paltani and Robert Petre and Ciro Pinto and Frederick S Porter and Katja Pottschmidt and Christopher S Reynolds and Samar Safi-Harb and Shinya Saito and Kazuhiro Sakai and Toru Sasaki and Goro Sato and Kosuke Sato and Rie Sato and Makoto Sawada and Norbert Schartel and Peter J Serlemtsos and Hiromi Seta and Megumi Shidatsu and Aurora Simionescu and Randall K Smith and Yang Soong and {\L}ukasz Stawarz and Yasuharu Sugawara and Satoshi Sugita and Andrew Szymkowiak and Hiroyasu Tajima and Hiromitsu Takahashi and Tadayuki Takahashi and Shin'ichiro Takeda and Yoh Takei and Toru Tamagawa and Takayuki Tamura and Takaaki Tanaka and Yasuo Tanaka and Yasuyuki T Tanaka and Makoto S Tashiro and Yuzuru Tawara and Yukikatsu Terada and Yuichi Terashima and Francesco Tombesi and Hiroshi Tomida and Yohko Tsuboi and Masahiro Tsujimoto and Hiroshi Tsunemi and Takeshi Go Tsuru and Hiroyuki Uchida and Hideki Uchiyama and Yasunobu Uchiyama and Shutaro Ueda and Yoshihiro Ueda and Shin'ichiro Uno and C Megan Urry and Eugenio Ursino and Shin Watanabe and Norbert Werner and Dan R Wilkins and Brian J Williams and Shinya Yamada and Hiroya Yamaguchi and Kazutaka Yamaoka and Noriko Y Yamasaki and Makoto Yamauchi and Shigeo Yamauchi and Tahir Yaqoob and Yoichi Yatsu and Daisuke Yonetoku and Irina Zhuravleva and Abderahmen Zoghbi and A J J Raassen},
  
	title = {Atomic data and spectral modeling constraints from high-resolution X-ray observations of the Perseus cluster with Hitomi},
  
	journal = {Publications of the Astronomical Society of Japan}
}

@ARTICLE{2014MNRAS.437.3939U,
       author = {{Urban}, O. and {Simionescu}, A. and {Werner}, N. and {Allen}, S.~W. and {Ehlert}, S. and {Zhuravleva}, I. and {Morris}, R.~G. and {Fabian}, A.~C. and {Mantz}, A. and {Nulsen}, P.~E.~J. and {Sanders}, J.~S. and {Takei}, Y.},
        title = "{Azimuthally resolved X-ray spectroscopy to the edge of the Perseus Cluster}",
      journal = {\mnras},
         year = 2014,
        month = feb,
       volume = {437},
       number = {4},
        pages = {3939-3961},
          doi = {10.1093/mnras/stt2209},
archivePrefix = {arXiv},
       eprint = {1307.3592},
 primaryClass = {astro-ph.CO},
       adsurl = {https://ui.adsabs.harvard.edu/abs/2014MNRAS.437.3939U}
}

@ARTICLE{2006ApJ...640..691V,
       author = {{Vikhlinin}, A. and {Kravtsov}, A. and {Forman}, W. and {Jones}, C. and {Markevitch}, M. and {Murray}, S.~S. and {Van Speybroeck}, L.},
        title = "{Chandra Sample of Nearby Relaxed Galaxy Clusters: Mass, Gas Fraction, and Mass-Temperature Relation}",
      journal = {\apj},
         year = 2006,
        month = apr,
       volume = {640},
       number = {2},
        pages = {691-709},
          doi = {10.1086/500288},
archivePrefix = {arXiv},
       eprint = {astro-ph/0507092},
 primaryClass = {astro-ph},
       adsurl = {https://ui.adsabs.harvard.edu/abs/2006ApJ...640..691V}
}

@ARTICLE{2017MNRAS.468.2506W,
       author = {{Walker}, S.~A. and {Hlavacek-Larrondo}, J. and {Gendron-Marsolais}, M. and {Fabian}, A.~C. and {Intema}, H. and {Sanders}, J.~S. and {Bamford}, J.~T. and {van Weeren}, R.},
        title = "{Is there a giant Kelvin-Helmholtz instability in the sloshing cold front of the Perseus cluster?}",
      journal = {\mnras},
         year = 2017,
        month = jun,
       volume = {468},
       number = {2},
        pages = {2506-2516},
          doi = {10.1093/mnras/stx640},
archivePrefix = {arXiv},
       eprint = {1705.00011},
 primaryClass = {astro-ph.CO},
       adsurl = {https://ui.adsabs.harvard.edu/abs/2017MNRAS.468.2506W}
}

@ARTICLE{schallmoser_2022,
       author = {{Schallmoser}, Simon and {Krippendorf}, Sven and {Chadha-Day}, Francesca and {Weller}, Jochen},
        title = "{Updated bounds on axion-like particles from X-ray observations}",
      journal = {\mnras},
         year = 2022,
        month = jul,
       volume = {514},
       number = {1},
        pages = {329-341},
          doi = {10.1093/mnras/stac1224},
archivePrefix = {arXiv},
       eprint = {2108.04827},
 primaryClass = {astro-ph.CO},
       adsurl = {https://ui.adsabs.harvard.edu/abs/2022MNRAS.514..329S}
}

@ARTICLE{vacca_2012,
       author = {{Vacca}, V. and {Murgia}, M. and {Govoni}, F. and {Feretti}, L. and {Giovannini}, G. and {Perley}, R.~A. and {Taylor}, G.~B.},
        title = "{The intracluster magnetic field power spectrum in A2199}",
      journal = {\aap},
         year = 2012,
        month = apr,
       volume = {540},
          eid = {A38},
        pages = {A38},
          doi = {10.1051/0004-6361/201116622},
archivePrefix = {arXiv},
       eprint = {1201.4119},
 primaryClass = {astro-ph.CO},
       adsurl = {https://ui.adsabs.harvard.edu/abs/2012A&A...540A..38V}
}

@ARTICLE{taylor_2006,
       author = {{Taylor}, G.~B. and {Gugliucci}, N.~E. and {Fabian}, A.~C. and {Sanders}, J.~S. and {Gentile}, G. and {Allen}, S.~W.},
        title = "{Magnetic fields in the centre of the Perseus cluster}",
      journal = {\mnras},
         year = 2006,
        month = jun,
       volume = {368},
       number = {4},
        pages = {1500-1506},
          doi = {10.1111/j.1365-2966.2006.10244.x},
archivePrefix = {arXiv},
       eprint = {astro-ph/0602622},
 primaryClass = {astro-ph},
       adsurl = {https://ui.adsabs.harvard.edu/abs/2006MNRAS.368.1500T}
}

@ARTICLE{sisk-reynes_2022,
       author = {{Sisk-Reyn{\'e}s}, J{\'u}lia and {Matthews}, James H. and {Reynolds}, Christopher S. and {Russell}, Helen R. and {Smith}, Robyn N. and {Marsh}, M.~C. David},
        title = "{New constraints on light axion-like particles using Chandra transmission grating spectroscopy of the powerful cluster-hosted quasar H1821+643}",
      journal = {\mnras},
         year = 2022,
        month = feb,
       volume = {510},
       number = {1},
        pages = {1264-1277},
          doi = {10.1093/mnras/stab3464},
archivePrefix = {arXiv},
       eprint = {2109.03261},
 primaryClass = {astro-ph.HE},
       adsurl = {https://ui.adsabs.harvard.edu/abs/2022MNRAS.510.1264S}
}

@ARTICLE{conlon_athena_2018,
       author = {{Conlon}, Joseph P. and {Day}, Francesca and {Jennings}, Nicholas and {Krippendorf}, Sven and {Muia}, Francesco},
        title = "{Projected bounds on ALPs from Athena}",
      journal = {\mnras},
         year = 2018,
        month = feb,
       volume = {473},
       number = {4},
        pages = {4932-4936},
          doi = {10.1093/mnras/stx2652},
archivePrefix = {arXiv},
       eprint = {1707.00176},
 primaryClass = {astro-ph.HE},
       adsurl = {https://ui.adsabs.harvard.edu/abs/2018MNRAS.473.4932C}
}

@ARTICLE{sisk-reynes_2023,
       author = {{Sisk-Reyn{\'e}s}, J{\'u}lia and {Reynolds}, Christopher S. and {Parker}, Michael L. and {Matthews}, James H. and {Marsh}, M.~C. David},
        title = "{Physics Beyond the Standard Model with Future X-Ray Observatories: Projected Constraints on Very-light Axion-like Particles with Athena and AXIS}",
      journal = {\apj},
         year = 2023,
        month = jul,
       volume = {951},
       number = {1},
          eid = {5},
        pages = {5},
          doi = {10.3847/1538-4357/acd116},
archivePrefix = {arXiv},
       eprint = {2211.05136},
 primaryClass = {astro-ph.HE},
       adsurl = {https://ui.adsabs.harvard.edu/abs/2023ApJ...951....5S}
}

@article{Zhou_2026,
doi = {10.3847/1538-4357/ae9f5d},
url = {https://doi.org/10.3847/1538-4357/ae9f5d},
year = {2026},
month = {sep},
publisher = {The American Astronomical Society},
volume = {1009},
number = {2},
pages = {233},
author = {Zhou, Yu and Liu, Jiejia and Takhistov, Volodymyr and Mitsuda, Kazuhisa},
title = {Probing Axion–Photon Mixing with High-resolution X-Ray Spectroscopy},
journal = {The Astrophysical Journal}
}

@ARTICLE{hiscocks+inprep,
       author = {{Hiscocks et al.~(in prep.)}},
        title = "{A novel exploration of photon--axion mixing with an idealised MHD simulation of a galaxy cluster merger}",
      journal = {in prep},
         year = {},
        month = sep,
       volume = {8},
        pages = {1159-1168},
          doi = {10.1038/s41550-024-02277-w},
archivePrefix = {arXiv},
       eprint = {2407.12266},
 primaryClass = {astro-ph.HE},
       adsurl = {https://ui.adsabs.harvard.edu/abs/2024NatAs...8.1159C}
}

@misc{ringwald_2024_reviewaxions,
      title={Review on Axions}, 
      author={Andreas Ringwald},
      year={2024},
      eprint={2404.09036},
      archivePrefix={arXiv},
      primaryClass={hep-ph},
      url={https://arxiv.org/abs/2404.09036}, 
}

@ARTICLE{ohare_2024_review,
       author = {{O'Hare}, Ciaran A.~J.},
        title = "{Cosmology of axion dark matter}",
      journal = {arXiv e-prints},
         year = 2024,
        month = mar,
          eid = {arXiv:2403.17697},
        pages = {arXiv:2403.17697},
          doi = {10.48550/arXiv.2403.17697},
archivePrefix = {arXiv},
       eprint = {2403.17697},
 primaryClass = {hep-ph},
       adsurl = {https://ui.adsabs.harvard.edu/abs/2024arXiv240317697O}
}

@ARTICLE{chadha-day_review_2022,
       author = {{Chadha-Day}, Francesca and {Ellis}, John and {Marsh}, David J.~E.},
        title = "{Axion dark matter: What is it and why now?}",
      journal = {Science Advances},
         year = 2022,
        month = feb,
       volume = {8},
       number = {8},
          eid = {eabj3618},
        pages = {eabj3618},
          doi = {10.1126/sciadv.abj3618},
archivePrefix = {arXiv},
       eprint = {2105.01406},
 primaryClass = {hep-ph},
       adsurl = {https://ui.adsabs.harvard.edu/abs/2022SciA....8J3618C}
}

@ARTICLE{wouters+brun_2013,
       author = {{Wouters}, Denis and {Brun}, Pierre},
        title = "{Constraints on Axion-like Particles from X-Ray Observations of the Hydra Galaxy Cluster}",
      journal = {\apj},
         year = 2013,
        month = jul,
       volume = {772},
       number = {1},
          eid = {44},
        pages = {44},
          doi = {10.1088/0004-637X/772/1/44},
archivePrefix = {arXiv},
       eprint = {1304.0989},
 primaryClass = {astro-ph.HE},
       adsurl = {https://ui.adsabs.harvard.edu/abs/2013ApJ...772...44W}
}

@ARTICLE{conlon_thermal-spectra_2016,
       author = {{Conlon}, Joseph P. and {Powell}, Andrew J. and {Marsh}, M.~C. David},
        title = "{Galaxy cluster thermal x-ray spectra constrain axionlike particles}",
      journal = {\prd},
         year = 2016,
        month = jun,
       volume = {93},
       number = {12},
          eid = {123526},
        pages = {123526},
          doi = {10.1103/PhysRevD.93.123526},
archivePrefix = {arXiv},
       eprint = {1509.06748},
 primaryClass = {hep-ph},
       adsurl = {https://ui.adsabs.harvard.edu/abs/2016PhRvD..93l3526C}
}

@ARTICLE{dominguez-fernandez_2024,
       author = {{Dom{\'\i}nguez-Fern{\'a}ndez}, P. and {ZuHone}, J. and {Weinberger}, R. and {Bellomi}, E. and {Hernquist}, L. and {Nulsen}, P. and {Brunetti}, G.},
        title = "{Jet Interaction with Galaxy Cluster Mergers}",
      journal = {\apj},
         year = 2024,
        month = dec,
       volume = {977},
       number = {2},
          eid = {221},
        pages = {221},
          doi = {10.3847/1538-4357/ad9028},
archivePrefix = {arXiv},
       eprint = {2406.19681},
 primaryClass = {astro-ph.HE},
       adsurl = {https://ui.adsabs.harvard.edu/abs/2024ApJ...977..221D}
}

@ARTICLE{reynolds_2020,
       author = {{Reynolds}, Christopher S. and {Marsh}, M.~C. David and {Russell}, Helen R. and {Fabian}, Andrew C. and {Smith}, Robyn and {Tombesi}, Francesco and {Veilleux}, Sylvain},
        title = "{Astrophysical Limits on Very Light Axion-like Particles from Chandra Grating Spectroscopy of NGC 1275}",
      journal = {\apj},
         year = 2020,
        month = feb,
       volume = {890},
       number = {1},
          eid = {59},
        pages = {59},
          doi = {10.3847/1538-4357/ab6a0c},
archivePrefix = {arXiv},
       eprint = {1907.05475},
 primaryClass = {hep-ph},
       adsurl = {https://ui.adsabs.harvard.edu/abs/2020ApJ...890...59R}
}

@ARTICLE{matthews_2022,
       author = {{Matthews}, James H. and {Reynolds}, Christopher S. and {Marsh}, M.~C. David and {Sisk-Reyn{\'e}s}, J{\'u}lia and {Rodman}, Payton E.},
        title = "{How Do Magnetic Field Models Affect Astrophysical Limits on Light Axion-like Particles? An X-Ray Case Study with NGC 1275}",
      journal = {\apj},
         year = 2022,
        month = may,
       volume = {930},
       number = {1},
          eid = {90},
        pages = {90},
          doi = {10.3847/1538-4357/ac5625},
archivePrefix = {arXiv},
       eprint = {2202.08875},
 primaryClass = {astro-ph.HE},
       adsurl = {https://ui.adsabs.harvard.edu/abs/2022ApJ...930...90M}
}

@ARTICLE{malyshev_2025_nature,
       author = {{Malyshev}, Denys and {Zadorozhna}, Lidiia and {Bidasyuk}, Yuriy and {Santangelo}, Andrea and {Ruchayskiy}, Oleg},
        title = "{Constraints on axion-like particles from active galactic nuclei seen through galaxy clusters}",
      journal = {Nature Astronomy},
         year = 2025,
        month = sep,
       volume = {9},
        pages = {1387-1395},
          doi = {10.1038/s41550-025-02621-8},
archivePrefix = {arXiv},
       eprint = {2506.02848},
 primaryClass = {astro-ph.HE},
       adsurl = {https://ui.adsabs.harvard.edu/abs/2025NatAs...9.1387M}
}

@ARTICLE{conlon_2017,
       author = {{Conlon}, Joseph P. and {Day}, Francesca and {Jennings}, Nicholas and {Krippendorf}, Sven and {Rummel}, Markus},
        title = "{Constraints on axion-like particles from non-observation of spectral modulations for X-ray point sources}",
      journal = {\jcap},
         year = 2017,
        month = jul,
       volume = {2017},
       number = {7},
          eid = {005},
        pages = {005},
          doi = {10.1088/1475-7516/2017/07/005},
archivePrefix = {arXiv},
       eprint = {1704.05256},
 primaryClass = {astro-ph.HE},
       adsurl = {https://ui.adsabs.harvard.edu/abs/2017JCAP...07..005C}
}

@ARTICLE{marsh_2017_m87,
       author = {{Marsh}, M.~C. David and {Russell}, Helen R. and {Fabian}, Andrew C. and {McNamara}, Brian R. and {Nulsen}, Paul and {Reynolds}, Christopher S.},
        title = "{A new bound on axion-like particles}",
      journal = {\jcap},
         year = 2017,
        month = dec,
       volume = {2017},
       number = {12},
          eid = {036},
        pages = {036},
          doi = {10.1088/1475-7516/2017/12/036},
archivePrefix = {arXiv},
       eprint = {1703.07354},
 primaryClass = {hep-ph},
       adsurl = {https://ui.adsabs.harvard.edu/abs/2017JCAP...12..036M}
}

@ARTICLE{berg_2017_ngc1275,
       author = {{Berg}, Marcus and {Conlon}, Joseph P. and {Day}, Francesca and {Jennings}, Nicholas and {Krippendorf}, Sven and {Powell}, Andrew J. and {Rummel}, Markus},
        title = "{Constraints on Axion-like Particles from X-Ray Observations of NGC1275}",
      journal = {\apj},
         year = 2017,
        month = oct,
       volume = {847},
       number = {2},
          eid = {101},
        pages = {101},
          doi = {10.3847/1538-4357/aa8b16},
archivePrefix = {arXiv},
       eprint = {1605.01043},
 primaryClass = {astro-ph.HE},
       adsurl = {https://ui.adsabs.harvard.edu/abs/2017ApJ...847..101B}
}

@ARTICLE{marsh_fourier_2022,
       author = {{Marsh}, M.~C. David and {Matthews}, James H. and {Reynolds}, Christopher and {Carenza}, Pierluca},
        title = "{Fourier formalism for relativistic axion-photon conversion with astrophysical applications}",
      journal = {\prd},
         year = 2022,
        month = jan,
       volume = {105},
       number = {1},
          eid = {016013},
        pages = {016013},
          doi = {10.1103/PhysRevD.105.016013},
archivePrefix = {arXiv},
       eprint = {2107.08040},
 primaryClass = {hep-ph},
       adsurl = {https://ui.adsabs.harvard.edu/abs/2022PhRvD.105a6013M}
}

@ARTICLE{wilczek_1978,
       author = {{Wilczek}, F.},
        title = "{Problem of strong P and T invariance in the presence of instantons}",
      journal = {\prl},
         year = 1978,
        month = jan,
       volume = {40},
       number = {5},
        pages = {279-282},
          doi = {10.1103/PhysRevLett.40.279},
       adsurl = {https://ui.adsabs.harvard.edu/abs/1978PhRvL..40..279W}
}

@ARTICLE{weinberg_1978,
       author = {{Weinberg}, Steven},
        title = "{A new light boson?}",
      journal = {\prl},
         year = 1978,
        month = jan,
       volume = {40},
       number = {4},
        pages = {223-226},
          doi = {10.1103/PhysRevLett.40.223},
       adsurl = {https://ui.adsabs.harvard.edu/abs/1978PhRvL..40..223W}
}

@ARTICLE{preskill_1983,
       author = {{Preskill}, John and {Wise}, Mark B. and {Wilczek}, Frank},
        title = "{Cosmology of the invisible axion}",
      journal = {Physics Letters B},
         year = 1983,
        month = jan,
       volume = {120},
       number = {1-3},
        pages = {127-132},
          doi = {10.1016/0370-2693(83)90637-8},
       adsurl = {https://ui.adsabs.harvard.edu/abs/1983PhLB..120..127P}
}

@ARTICLE{abbott+sikivie_1983,
       author = {{Abbott}, L.~F. and {Sikivie}, P.},
        title = "{A cosmological bound on the invisible axion}",
      journal = {Physics Letters B},
         year = 1983,
        month = jan,
       volume = {120},
       number = {1-3},
        pages = {133-136},
          doi = {10.1016/0370-2693(83)90638-X},
       adsurl = {https://ui.adsabs.harvard.edu/abs/1983PhLB..120..133A}
}

@INCOLLECTION{raffelt_2008_astro_iiqa,
       author = {{Raffelt}, Georg G.},
        title = "{Astrophysical Axion Bounds}",
    booktitle = {Axions},
         year = 2008,
       editor = {{Kuster}, Markus and {Raffelt}, Georg and {Beltr{\'a}n}, Berta},
       volume = {741},
        pages = {51},
          doi = {10.1007/978-3-540-73518-2_3},
       adsurl = {https://ui.adsabs.harvard.edu/abs/2008LNP...741...51R}
}

@ARTICLE{raffelt_1990_astro_i,
       author = {{Raffelt}, Georg G.},
        title = "{Astrophysical methods to constrain axions and other novel particle phenomena}",
      journal = {\physrep},
         year = 1990,
        month = dec,
       volume = {198},
       number = {1-2},
        pages = {1-113},
          doi = {10.1016/0370-1573(90)90054-6},
       adsurl = {https://ui.adsabs.harvard.edu/abs/1990PhR...198....1R}
}

@ARTICLE{raffelt_1988_mixing,
       author = {{Raffelt}, Georg and {Stodolsky}, Leo},
        title = "{Mixing of the photon with low-mass particles}",
      journal = {\prd},
         year = 1988,
        month = mar,
       volume = {37},
       number = {5},
        pages = {1237-1249},
          doi = {10.1103/PhysRevD.37.1237},
       adsurl = {https://ui.adsabs.harvard.edu/abs/1988PhRvD..37.1237R}
}

@ARTICLE{dine+fischler_1983,
       author = {{Dine}, Michael and {Fischler}, Willy},
        title = "{The not-so-harmless axion}",
      journal = {Physics Letters B},
         year = 1983,
        month = jan,
       volume = {120},
       number = {1-3},
        pages = {137-141},
          doi = {10.1016/0370-2693(83)90639-1},
       adsurl = {https://ui.adsabs.harvard.edu/abs/1983PhLB..120..137D}
}

@ARTICLE{arvanitaki_axiverse_2010,
       author = {{Arvanitaki}, Asimina and {Dimopoulos}, Savas and {Dubovsky}, Sergei and {Kaloper}, Nemanja and {March-Russell}, John},
        title = "{String axiverse}",
      journal = {\prd},
         year = 2010,
        month = jun,
       volume = {81},
       number = {12},
          eid = {123530},
        pages = {123530},
          doi = {10.1103/PhysRevD.81.123530},
archivePrefix = {arXiv},
       eprint = {0905.4720},
 primaryClass = {hep-th},
       adsurl = {https://ui.adsabs.harvard.edu/abs/2010PhRvD..81l3530A}
}

@misc{AxionLimits,
  author       = {Ciaran O'Hare},
  title        = {cajohare/AxionLimits: AxionLimits},
  month        = jul,
  year         = 2020,
  publisher    = {Zenodo},
  version      = {v1.0},
  doi          = {10.5281/zenodo.3932430},
  howpublished = {\url{https://cajohare.github.io/AxionLimits/}}
}

@ARTICLE{cash_1979,
       author = {{Cash}, W.},
        title = "{Parameter estimation in astronomy through application of the likelihood ratio.}",
      journal = {\apj},
         year = 1979,
        month = mar,
       volume = {228},
        pages = {939-947},
          doi = {10.1086/156922},
       adsurl = {https://ui.adsabs.harvard.edu/abs/1979ApJ...228..939C}
}

@ARTICLE{pakmor_2011,
       author = {{Pakmor}, Ruediger and {Bauer}, Andreas and {Springel}, Volker},
        title = "{Magnetohydrodynamics on an unstructured moving grid}",
      journal = {\mnras},
         year = 2011,
        month = dec,
       volume = {418},
       number = {2},
        pages = {1392-1401},
          doi = {10.1111/j.1365-2966.2011.19591.x},
archivePrefix = {arXiv},
       eprint = {1108.1792},
 primaryClass = {astro-ph.IM},
       adsurl = {https://ui.adsabs.harvard.edu/abs/2011MNRAS.418.1392P}
}

@ARTICLE{springel_2010,
       author = {{Springel}, Volker},
        title = "{E pur si muove: Galilean-invariant cosmological hydrodynamical simulations on a moving mesh}",
      journal = {\mnras},
         year = 2010,
        month = jan,
       volume = {401},
       number = {2},
        pages = {791-851},
          doi = {10.1111/j.1365-2966.2009.15715.x},
archivePrefix = {arXiv},
       eprint = {0901.4107},
 primaryClass = {astro-ph.CO},
       adsurl = {https://ui.adsabs.harvard.edu/abs/2010MNRAS.401..791S}
}

@ARTICLE{behara_2026,
       author = {{Behara}, Sasi M. and {Seta}, Amit},
        title = "{Non-Gaussian Magnetic Structures in the Small-Scale Turbulent Dynamo}",
      journal = {\mnras},
         year = 2026,
        month = apr,
       volume = {547},
       number = {3},
          eid = {stag348},
        pages = {stag348},
          doi = {10.1093/mnras/stag348},
archivePrefix = {arXiv},
       eprint = {2511.03072},
 primaryClass = {astro-ph.GA},
       adsurl = {https://ui.adsabs.harvard.edu/abs/2026MNRAS.547ag348B}
}

@ARTICLE{govoni+ferreti_2004,
       author = {{Govoni}, Federica and {Feretti}, Luigina},
        title = "{Magnetic Fields in Clusters of Galaxies}",
      journal = {International Journal of Modern Physics D},
         year = 2004,
        month = jan,
       volume = {13},
       number = {8},
        pages = {1549-1594},
          doi = {10.1142/S0218271804005080},
archivePrefix = {arXiv},
       eprint = {astro-ph/0410182},
 primaryClass = {astro-ph},
       adsurl = {https://ui.adsabs.harvard.edu/abs/2004IJMPD..13.1549G}
}

@ARTICLE{deAngelis_2011,
       author = {{de Angelis}, Alessandro and {Galanti}, Giorgio and {Roncadelli}, Marco},
        title = "{Relevance of axionlike particles for very-high-energy astrophysics}",
      journal = {\prd},
         year = 2011,
        month = nov,
       volume = {84},
       number = {10},
          eid = {105030},
        pages = {105030},
          doi = {10.1103/PhysRevD.84.105030},
archivePrefix = {arXiv},
       eprint = {1106.1132},
 primaryClass = {astro-ph.HE},
       adsurl = {https://ui.adsabs.harvard.edu/abs/2011PhRvD..84j5030D}
}

@ARTICLE{bonafede_2010_coma,
       author = {{Bonafede}, A. and {Feretti}, L. and {Murgia}, M. and {Govoni}, F. and {Giovannini}, G. and {Dallacasa}, D. and {Dolag}, K. and {Taylor}, G.~B.},
        title = "{The Coma cluster magnetic field from Faraday rotation measures}",
      journal = {\aap},
         year = 2010,
        month = apr,
       volume = {513},
          eid = {A30},
        pages = {A30},
          doi = {10.1051/0004-6361/200913696},
archivePrefix = {arXiv},
       eprint = {1002.0594},
 primaryClass = {astro-ph.CO},
       adsurl = {https://ui.adsabs.harvard.edu/abs/2010A&A...513A..30B}
}

@ARTICLE{vazza_2018,
       author = {{Vazza}, F. and {Angelinelli}, M. and {Jones}, T.~W. and {Eckert}, D. and {Br{\"u}ggen}, M. and {Brunetti}, G. and {Gheller}, C.},
        title = "{The turbulent pressure support in galaxy clusters revisited}",
      journal = {\mnras},
         year = 2018,
        month = nov,
       volume = {481},
       number = {1},
        pages = {L120-L124},
          doi = {10.1093/mnrasl/sly172},
archivePrefix = {arXiv},
       eprint = {1809.02690},
 primaryClass = {astro-ph.CO},
       adsurl = {https://ui.adsabs.harvard.edu/abs/2018MNRAS.481L.120V}
}

@ARTICLE{konietzka_2025,
       author = {{Konietzka}, Ralf M. and {Connor}, Liam and {Semenov}, Vadim A. and {Beane}, Angus and {Springel}, Volker and {Hernquist}, Lars},
        title = "{Ray-tracing Fast Radio Bursts Through IllustrisTNG: Cosmological Dispersion Measures from Redshift 0 to 5.5}",
      journal = {arXiv e-prints},
         year = 2025,
        month = jul,
          eid = {arXiv:2507.07090},
        pages = {arXiv:2507.07090},
          doi = {10.48550/arXiv.2507.07090},
archivePrefix = {arXiv},
       eprint = {2507.07090},
 primaryClass = {astro-ph.CO},
       adsurl = {https://ui.adsabs.harvard.edu/abs/2025arXiv250707090K}
}

@ARTICLE{carenza_2023,
       author = {{Carenza}, Pierluca and {Sharma}, Ramkishor and {Marsh}, M.~C. David and {Brandenburg}, Axel and {Ravensburg}, Eike},
        title = "{Magnetohydrodynamics predicts heavy-tailed distributions of axion-photon conversion}",
      journal = {\prd},
         year = 2023,
        month = nov,
       volume = {108},
       number = {10},
          eid = {103029},
        pages = {103029},
          doi = {10.1103/PhysRevD.108.103029},
archivePrefix = {arXiv},
       eprint = {2208.04333},
 primaryClass = {hep-ph},
       adsurl = {https://ui.adsabs.harvard.edu/abs/2023PhRvD.108j3029C}
}

@ARTICLE{2024ApJ...965...33C,
       author = {{Creech}, Samantha and {Wik}, Daniel R. and {Rossland}, Steven and {T{\"u}mer}, Ay{\textcommabelow s}eg{\"u}l and {Wong}, Ka-Wah and {Walker}, Stephen A.},
        title = "{The NuSTAR View of Perseus: The Intracluster Medium and a Peculiar Hard Excess}",
      journal = {\apj},
         year = 2024,
        month = apr,
       volume = {965},
       number = {1},
          eid = {33},
        pages = {33},
          doi = {10.3847/1538-4357/ad2838},
archivePrefix = {arXiv},
       eprint = {2401.16616},
 primaryClass = {astro-ph.HE},
       adsurl = {https://scixplorer.org/abs/2024ApJ...965...33C}
}

@ARTICLE{2026arXiv260508349H,
       author = {{Hopkins}, Philip F. and {Silich}, Emily M. and {Sayers}, Jack and {Ponnada}, Sam B. and {Sands}, Isabel S.},
        title = "{An Inverse-Compton-Boosted Cool Core Unifies Perseus's Radio and X-ray Halos}",
      journal = {arXiv e-prints},
         year = 2026,
        month = may,
          eid = {arXiv:2605.08349},
        pages = {arXiv:2605.08349},
          doi = {10.48550/arXiv.2605.08349},
archivePrefix = {arXiv},
       eprint = {2605.08349},
 primaryClass = {astro-ph.HE},
       adsurl = {https://scixplorer.org/abs/2026arXiv260508349H}
}

@ARTICLE{2021ApJ...911...56G,
       author = {{Gendron-Marsolais}, M.-L. and {Hull}, C.~L.~H. and {Perley}, R. and {Rudnick}, L. and {Kraft}, R. and {Hlavacek-Larrondo}, J. and {Fabian}, A.~C. and {Roediger}, E. and {van Weeren}, R.~J. and {Richard-Laferri{\`e}re}, A. and et al.},
        title = "{VLA Resolves Unexpected Radio Structures in the Perseus Cluster of Galaxies}",
      journal = {\apj},
         year = 2021,
        month = apr,
       volume = {911},
       number = {1},
          eid = {56},
        pages = {56},
          doi = {10.3847/1538-4357/abddbb},
archivePrefix = {arXiv},
       eprint = {2101.05305},
 primaryClass = {astro-ph.GA},
       adsurl = {https://scixplorer.org/abs/2021ApJ...911...56G}
}

\end{document}